\documentclass[superscriptaddress,amsmath,amssymb,10pt]{revtex4-2}

\usepackage[margin=0.9in]{geometry}

\usepackage[utf8]{inputenc}
\usepackage[T1]{fontenc}
\usepackage{graphicx}
\usepackage{array}
\newcolumntype{K}[1]{>{\centering\arraybackslash}p{#1}}
\usepackage{braket}
\usepackage{svg}
\usepackage{csquotes}
\usepackage{xspace}
\usepackage{algorithmic}

\usepackage{booktabs}
\usepackage{multirow}
\usepackage{color,soul}
\usepackage{mathtools}
\usepackage[hypertexnames=false]{hyperref}

\usepackage{bm}
\usepackage{bbm}
\usepackage{bbold}

\usepackage{xcolor}
\usepackage{colortbl}
\definecolor{bestcell}{RGB}{212,236,214}

\definecolor{riverlane_green}{RGB}{0, 111, 98}
\definecolor{riverlane_light_green}{RGB}{0, 150, 143}
\definecolor{riverlane_orange}{RGB}{255, 117, 0}
\definecolor{riverlane_red}{RGB}{220, 68, 5}
\definecolor{riverlane_pink}{RGB}{207, 111, 127}
\hypersetup{
  colorlinks = true, % Colours links instead of ugly boxes
  urlcolor = riverlane_green, % Colour for external hyperlinks
  linkcolor = riverlane_green, % Colour of internal links
  citecolor = riverlane_green % Colour of citations
}

\usepackage[capitalise]{cleveref}

\usepackage{siunitx}

\usepackage{enumitem}

\usepackage{pifont,xcolor}
\definecolor{softgreen}{rgb}{0.1,0.5,0.1}

\usepackage{placeins} % \FloatBarrier: the figures of a section before the next one
\begin{document}

\title{Gradual Patch Rotations: Logical Hadamards at a Quarter of the Space-Time Volume in the Rotated Surface Code}
\author{Modesto Orozco-Ruiz}
\author{Ophelia Crawford}
\affiliation{Riverlane, Cambridge, CB2 3BZ, UK}

\thispagestyle{plain}
\pagestyle{plain}

\begin{abstract}
Patch rotations and logical Hadamard gates in the rotated surface code are conventionally built from purely spatial deformation steps, each of which displaces logical corners within a single time slice and is followed by $d$ rounds of syndrome extraction. We introduce a family of gradual patch rotations in which the logical corners are displaced by two rows every two rounds while syndrome extraction continues, so that their world lines are inclined in space-time. The members of the family differ in how the displacements of the corners are divided between the growth and the contraction of the patch, and so trade the number of rounds against the space needed around the patch. The smallest leading-order space-time volume in the family, $3d^3/2$, is attained in about $d$ rounds. It is a quarter of the volume of the known rotation that brings the patch back to its original support, and we show that no such rotation can do better to leading order. Completed by a transversal Hadamard layer and an in-place background-lattice change, the rotations
yield logical Hadamard gates with the same reduction in volume, which preserve the circuit-level fault distance $d$ with a six-layer syndrome-extraction schedule set by a single rule. Under SI1000 noise at a physical error rate of $1.3\times10^{-3}$, their logical error probability is $34\%$ to $65\%$ lower than that
of the earlier time-like logical Hadamard gates at $d=3$ to $11$. The flexibility of the family makes it applicable to a range of settings. Three applications illustrate it: logical Hadamards on two patches that share a free region, a logical Hadamard applied to a patch while it is being moved, and a shorter measurement of the outer-code checks of one-dimensional yoked surface codes.
\end{abstract}

\maketitle

\section{Introduction}

Quantum error correction protects logical information by encoding it
redundantly in many physical qubits and repeatedly measuring a set of
commuting checks, whose outcomes reveal errors without disturbing the encoded
state~\cite{shor1995scheme,gottesman1997stabilizer}. The surface
code~\cite{kitaev2003fault,bravyi1998quantum,dennis2002topological} is the
leading candidate for fault-tolerant quantum computation with planar
hardware. Its checks act on at most four neighbouring qubits of a square lattice, so that its syndrome extraction needs only nearest-neighbour couplings on a square grid of qubits, or even on a hexagonal grid with three couplings per qubit~\cite{mcewen2023relaxing}. Its threshold under circuit-level noise is about
$1\%$~\cite{fowler2012surface}, and its syndromes are decoded efficiently by
matching~\cite{dennis2002topological,higgott2025sparse}. In its rotated
form~\cite{bombin2007optimal,horsman2012surgery,tomita2014low}, a patch of
$d\times d$ data qubits encodes one logical qubit with distance $d$, and
$d^2-1$ auxiliary qubits measure its checks.

\begin{figure}[t]
  \centering
  \includegraphics{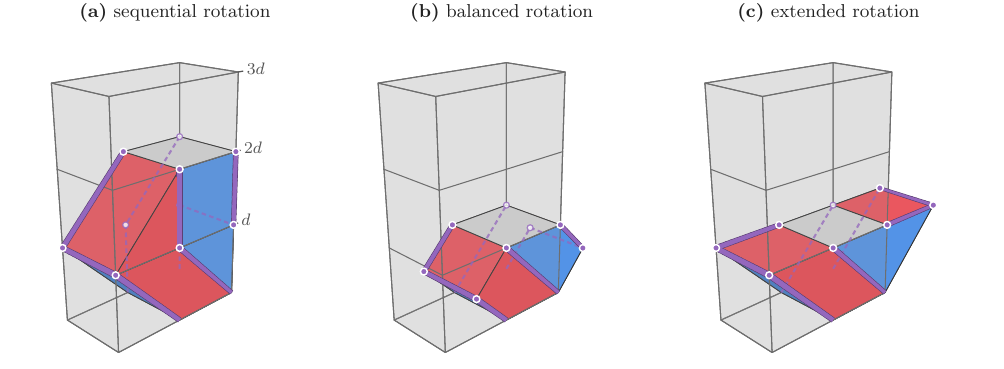}
  \caption{Space-time volumes of three representative gradual patch rotations introduced in this work in the limit
  of large distance $d$, with lengths in units of $d$ rows and time in units of $d$ rounds, drawn inside the volume of the earlier rotation with return~\cite{litinski2019game,gidney2023yoked} (grey): (a)~the sequential rotation (\Cref{sec:gradual-rotation}), (b)~the balanced rotation
  (\Cref{sec:balanced-rotation}), and (c)~the extended rotation
  (\Cref{app:extended}), whose grown ends are removed in a single step (red
  faces at the top). The earlier construction holds a patch of $d\times2d$
  data qubits for $d$ rounds after each of its growth, boundary deformation, and regrowth. The walls swept out by the boundaries of the patch are coloured by boundary type (red: $X$-type, blue:
  $Z$-type), grey faces are the initial and final patches, and purple lines
  are the world lines of the logical corners, dashed where hidden. In this
  limit, the logical Hadamards have the shapes of the corresponding
  rotations, and the volume of the earlier logical
  Hadamard~\cite{geher2024error}, $6d^3$, is reduced to $3d^3$, $3d^3/2$, and
  $2d^3$, respectively (\Cref{sec:volume}).}
  \label{fig:highlight}
\end{figure}

On hardware with fixed nearest-neighbour connectivity, logical circuits on the rotated surface
code~\cite{fowler2012surface,horsman2012surgery} are compiled within the
lattice-surgery paradigm~\cite{horsman2012surgery,litinski2019game,gidney2019low}
as sequences of patch deformations~\cite{bombin2009quantum,vuillot2019code}, such as growth, contraction, merging, and splitting, executed through repeated rounds of syndrome extraction. Their cost is measured by the space-time volume, the sum over rounds of the number of data qubits held active, and with the rotated surface code now demonstrated below threshold~\cite{google2023suppressing,google2024below}, this volume has become a practical concern~\cite{beverland2022assessing}. It can be reduced
by using codes with a higher encoding rate~\cite{bravyi2024high} or, within the surface code, by scheduling the deformations that implement each logical operation more
efficiently~\cite{litinski2019game,gidney2019low,chamberland2022universal}. This work follows the
second approach.

One such operation is the logical Hadamard. A
transversal Hadamard layer exchanges the logical operators $\bar X$ and $\bar Z$, but it also exchanges the types of all checks. The result is a valid patch, but not the original one. Every plaquette now carries a check of the opposite type, and the $X$- and $Z$-type boundaries are exchanged, so that the patch is the original one rotated by $90^{\circ}$~\cite{horsman2012surgery, litinski2019game}. Since a logical gate should return the patch to its original stabilizer group, the transversal layer is combined, as in the time-like and space-like logical Hadamards of  Ref.~\cite{geher2024error}, with a patch rotation, which restores the orientation of the boundaries, and with a change of the background lattice, which restores the type of the check on every plaquette and thereby the positions of the weight-2 checks along the boundaries. With long-range or reconfigurable
connectivity, both can be replaced by a permutation of the data qubits that
reflects the patch about a diagonal, which makes the logical Hadamard
fold-transversal~\cite{moussa2016transversal,breuckmann2024fold}, as proposed for reconfigurable neutral-atom arrays~\cite{chen2026transversal}. With nearest-neighbour couplings on a
fixed planar grid, as in superconducting
processors~\cite{krinner2022realizing,google2023suppressing,google2024below}, the rotation is instead realized by a deformation of the patch that moves its logical corners along the
boundary~\cite{brown2017poking,horsman2012surgery,litinski2019game}.

The same rotation enters other parts of lattice-surgery compilation. It serves as a routing step that presents the required boundary of a patch to a neighbour
before a merge~\cite{litinski2019game}. In yoked surface
codes~\cite{gidney2023yoked}, patches are concatenated with an outer code whose checks are the products of $\bar X$ and of $\bar Z$ over a row of patches. Every patch is rotated between the two lattice surgeries that measure these checks, and this rotation accounts for a quarter of their volume.

The rotation can be described, like any patch deformation, in space-time, in which the
boundary segments of a patch sweep out walls of their type and its logical
corners trace world lines along which walls of the two types
meet~\cite{bombin2023logical}. A logical error is a chain of faults
that joins two walls of the same type, so that the distance is preserved as
long as such walls, which the world lines of the corners separate, never
come closer than $d$ in space-time. The established constructions ensure this by holding the patch for $d$ rounds of syndrome extraction after each deformation step, and these rounds set their cost (\Cref{sec:background}). Recent work on the logical $S$ gate avoids them~\cite{hirai2026spacetime} by moving a logical corner, as a twist defect~\cite{bombin2010topological,litinski2018twist}, across the patch gradually, in small steps, while syndrome extraction continues, so that, on the scale of the
patch, its world line is inclined in space-time rather than confined to a single time slice.

In this work, we make patch rotations gradual. The logical corners advance along the boundary while the patch grows and contracts, in steps of two rows at most every two rounds, rather than being displaced by $d$ rows at once and held for $d$ rounds. Their world lines are then inclined by about one row per round, the fastest motion that preserves the full circuit-level distance. As a result, a rotation can be constructed that takes a quarter of the space-time volume of the established constructions, $3d^3/2$ instead of $6d^3$ to leading order in $d$, which is the lower bound that we derive for such rotations~(\Cref{sec:volume-bound}). Since each corner can move during either the growth or the contraction of the patch, the construction is not a single protocol but a family, whose members trade the number of rounds against the free space around the patch.

Three members illustrate the trade-off. The sequential rotation (\Cref{fig:highlight}(a)) needs free space on one side of the patch only, but its corners move one after the other, so that it takes about $2d$ rounds and a leading-order volume of $3d^3$. Growing the patch on both sides lets the corners move together, and the balanced rotation (\Cref{fig:highlight}(b)), which grows it by about $d/2$ rows on each side, halves both, taking about $d$ rounds and attaining the lower bound of $3d^3/2$. Growing the patch further, by $d-1$ rows on each side, saves two more rounds, so that the extended rotation (\Cref{fig:highlight}(c)) takes the fewest rounds in the family, $d+1$, but its larger patch raises the leading-order volume to $2d^3$, still only a third of that of the rotation with return. The logical Hadamards built on these rotations inherit the same gains, and \Cref{tab:volume} compares the rounds, space-time volume, and largest patch of all these constructions with those of the earlier ones.

\begin{table}[t]
  \caption{Syndrome-extraction rounds, space-time volume in data-qubit
  rounds, and largest number of data qubits of each construction, with the
  rounds of the initial and final patches excluded. The balanced constructions differ for even $n=(d-1)/2$, at $d=5,9,\dots$, and for odd $n$, at $d=7,11,\dots$, and are listed separately. At $d=3$, the balanced rotation coincides with the extended one. Entries in bold are the constructions
  introduced in this work; the others are those of the cited references, for the grown patch given in the last column.}
  \label{tab:volume}
    \begin{ruledtabular}
  \begin{tabular}{lccc}
    Construction & Rounds & Volume & Largest patch \\
    \hline
    \multicolumn{4}{l}{\emph{Rotation onto the original support}} \\
    Rotation with return~\cite{litinski2019game,gidney2023yoked}
      & $3d+1$ & $6d^3-2d^2$ & $d(2d-1)$ \\
    \textbf{Sequential gradual rotation (\Cref{sec:gradual-rotation})}
      & {\boldmath$2d+2$} & {\boldmath$3d^3+6d^2-5d$} & {\boldmath$d(2d-1)$} \\
    \textbf{Balanced gradual rotation (\Cref{sec:balanced-rotation}), even $n$}
      & {\boldmath$d+3$} & {\boldmath$(3d^3+16d^2-11d)/2$} & {\boldmath$d(2d-1)$} \\
    \textbf{Balanced gradual rotation (\Cref{sec:balanced-rotation}), odd $n$}
      & \boldmath$d+3$ & \boldmath$(3d^3+16d^2-7d)/2$ & \boldmath$d(2d+1)$ \\
    \textbf{Extended gradual rotation (\Cref{app:extended})}
      & {\boldmath$d+1$} & {\boldmath$2d^3+5d^2-5d$} & {\boldmath$d(3d-2)$} \\
    \hline
    \multicolumn{4}{l}{\emph{Displaced rotation}} \\
    Displaced rotation~\cite{litinski2019game,gidney2023yoked}
      & $2d$ & $4d^3-2d^2$ & $d(2d-1)$ \\
    \textbf{Sequential gradual displaced rotation (\Cref{sec:gradual-rotation})}
      & {\boldmath$2d+2$} & {\boldmath$3d^3+6d^2-5d$} & {\boldmath$d(2d-1)$} \\
    \hline
    \multicolumn{4}{l}{\emph{Logical Hadamard}} \\
    Time- and space-like logical Hadamards~\cite{geher2024error}
      & $3d+3$ & $6d^3+2d^2-d$ & $2d^2$ \\
    \textbf{Sequential gradual logical Hadamard (\Cref{sec:hadamard})}
      & {\boldmath$2d+3$} & {\boldmath$3d^3+7d^2-5d$} & {\boldmath$d(2d-1)$} \\
    \textbf{Balanced gradual logical Hadamard (\Cref{sec:hadamard}), even $n$}
      & {\boldmath$d+4$} & {\boldmath$(3d^3+18d^2-11d)/2$} & {\boldmath$d(2d-1)$} \\
    \textbf{Balanced gradual logical Hadamard (\Cref{sec:hadamard}), odd $n$}
      & \boldmath$d+4$ & \boldmath$(3d^3+18d^2-7d)/2$ & \boldmath$d(2d+1)$ \\
    \textbf{Extended gradual logical Hadamard (\Cref{app:extended})}
      & {\boldmath$d+2$} & {\boldmath$2d^3+6d^2-5d$} & {\boldmath$d(3d-2)$} \\
  \end{tabular}
  \end{ruledtabular}
\end{table}

The sequence of patches fixes the world lines of the logical corners, and with them the separation of the walls, but not the circuits that measure the checks. In these circuits, faults on auxiliary qubits (long hooks~\cite{tomita2014low}) and data-qubit errors that arise between the gates of two checks (short hooks) can shorten a logical error, depending on how the order of the two-qubit gates orients them, in particular at the transitions between patches, where checks are introduced or removed. We give two schedules that orient both in every rotation of the family, a six-layer schedule (\Cref{fig:schedule-orders}) and a fully spaced schedule with two blocks of four layers (\Cref{app:spaced}). We verify numerically that both preserve the circuit-level fault distance $d$ in every case that we simulated, up to $d=17$. With the six-layer schedule and under
the SI1000 noise model, the logical error probability of their logical
Hadamards is $34\%$ to $65\%$ lower than that of the time-like logical
Hadamard of Ref.~\cite{geher2024error} at $d=3$ to~$11$, at a physical error rate of $p=1.3\times10^{-3}$.

The family also offers flexibility beyond the cost of a single rotation. Since the gradual rotations of the family differ in the space that they require, the family can be
matched to the setting in which the rotation is performed, that is, to the free space
around the patch, to the operations nearby, and to the distance, which
decides whether the balanced or the extended rotation has the smaller volume
(\Cref{sec:volume}). Two patches
on either side of a free region, for instance, can rotate at the same time,
each growing into about half of it and by
as many rows on its other side. Because the gradual rotations acquire and
release space two rows at a time, neighbouring operations can, moreover,
begin while a logical Hadamard is still in progress, and a patch that is
being moved can receive a logical Hadamard on the way, delaying the patches
that follow it by $2d+4$ rounds rather than the $5d+1$ of the time-like logical Hadamard. As a routing step, the
sequential rotation reorients a patch with a smaller leading-order volume than the
construction of Ref.~\cite{litinski2019game} (\Cref{tab:volume}), and in a
one-dimensional yoked
surface code, a gradual rotation of a merged patch reduces the number of
rounds needed to measure both types of outer-code check from $8d$ to $6d+2$.

The paper is organized as follows. \Cref{sec:background} reviews the earlier
constructions, and \Cref{sec:overview} describes the space-time picture of a
deformation on which our rotations rest. \Cref{sec:protocol} then presents the sequential and balanced rotations and places them in a family, \Cref{sec:hadamard} completes them into logical Hadamards and compares their costs with those of the earlier constructions, \Cref{sec:schedules} gives
the syndrome-extraction schedule, and \Cref{sec:numerics,sec:applications}
report the numerical results and the applications. The appendices define the family and describe the extended rotation step by step, derive the round counts
and volumes and the lower bound on the leading-order volume, give a fully spaced schedule and the simulation
methods, and describe the measurement of the outer-code checks of a yoked
surface code.

\section{Patch rotation and logical Hadamard}
\label{sec:background}

This section reviews the patch rotation of
Refs.~\cite{litinski2019game,gidney2023yoked} and the logical-Hadamard
constructions of Ref.~\cite{geher2024error} on which ours build.

\subsection{Rotated surface code and logical corners}
\label{sec:notation}

\begin{figure}[t]
  \centering
  \includegraphics{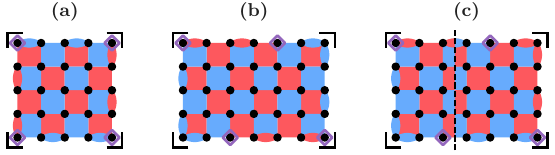}
  \caption{Distance-five rotated surface-code patches: (a) the undeformed patch, with $Z$-type upper and lower edges and $X$-type left and right edges; (b) a segmented patch, whose upper
  and lower edges each carry an $X$-type and a $Z$-type segment; and (c) the same segmented patch with a
  domain wall (dashed). Black dots are data qubits,
  red and blue regions are $X$- and $Z$-type checks, and split red/blue
  regions are mixed-Pauli checks. Black brackets outside the patch mark physical corners and
  purple diamonds mark logical corners.}
  \label{fig:patch-geometry}
\end{figure}

We use the rotated surface code (\Cref{fig:patch-geometry}), with weight-four $X$- and $Z$-type checks in the bulk and weight-two checks on the boundary, each measured through an auxiliary qubit at its centre. Parts of the boundary with weight-two $X$-type or $Z$-type checks form \emph{$X$-type} or \emph{$Z$-type segments}, on which strings of errors of the same type can end undetected, and \emph{logical corners} are the data qubits where segments of the two types meet. A patch with four logical corners encodes one logical qubit, whose logical operators $\bar X$ and $\bar Z$ are strings of $X$ and $Z$ operators joining its two segments of the same type.

The rotations below start from the distance-$d$ patch of \Cref{fig:patch-geometry}(a), with $d$ odd, which we call the undeformed patch. Its upper and lower edges are $Z$-type and its left and right edges $X$-type, so that its logical corners coincide with its geometric corners. This choice only fixes a starting configuration, and the other choices are equivalent to it by symmetry. During a deformation, an edge can carry several segments, so that a logical corner lies in its interior, and a segment can turn around a geometric corner that is not a logical one (\Cref{fig:patch-geometry}(b)). Moving the logical corners changes the segments that the logical operators join, and the rotations below are described by their motion. These definitions apply to patches without a domain wall. A domain wall (\Cref{fig:patch-geometry}(c)), which appears here only in the space-like construction of Ref.~\cite{geher2024error} (\Cref{sec:logical-hadamard}), interchanges the two types of checks on its two sides, with mixed-Pauli checks along it, so that a string of errors changes its type where it crosses the wall.

\subsection{Patch rotation}
\label{sec:patch-rotation}
\label{sec:rotation-deformation}

\begin{figure}[t]
  \centering
  \includegraphics{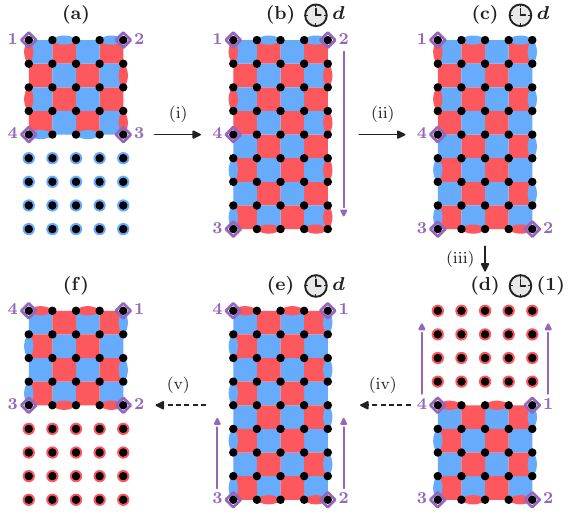}
  \caption{Patch rotation with a grown patch of $h=2d-1$ rows at distance
  $d=5$: (a)~initial patch, (b)~grown patch, (c)~patch after the boundary
  deformation, and (d)~contracted, rotated patch; the dashed arrows lead
  through (e) to (f) in the return to the original support. Colours and
  markers are as in \Cref{fig:patch-geometry}, and the clock gives the number of rounds for which each patch is measured; the round of (d), in parentheses, is needed only for the
  return. Data qubits reset or measured in a step are drawn as weight-one
  stabilizers in the colour of their basis, and purple arrows beside the boundary show where a logical corner moves along it in the next step.}
  \label{fig:literature-patch-rotation}
\end{figure}

A patch rotation turns the boundary of a patch by $90^{\circ}$ while the
chequerboard of bulk check types stays fixed, so that each edge takes the type of the
edge before it in clockwise order, and each logical corner advances by one
position clockwise. We number the logical corners of the undeformed patch $1$ to $4$
clockwise from the upper-left corner (\Cref{fig:literature-patch-rotation}(a)), so that the rotated patch has $X$-type upper and lower edges and $Z$-type left and right edges.
The established construction~\cite{litinski2019game} realizes the rotation
in three steps on a patch grown to $h$ rows, with $h=2d-1$ in
Ref.~\cite{gidney2023yoked} and $h=2d$ in Ref.~\cite{geher2024error}.
\begin{enumerate}[label=(\roman*)]
  \item \emph{Growth.} The patch is extended downward by $h-d$ rows, with the
  added data qubits prepared in the $Z$ basis, and corner~$3$ moves to the
  new lower-left corner, while corner~$4$ stays in place, now in the
  interior of the left edge (\Cref{fig:literature-patch-rotation}(b)).
  \item \emph{Boundary deformation.} The weight-two $X$-type checks on the
  right edge are replaced by $Z$-type ones, so that corner~$2$ moves from the
  upper-right to the lower-right corner (\Cref{fig:literature-patch-rotation}(c)).
  \item \emph{Contraction.} The upper $h-d$ rows are measured in the $X$
  basis, so that corner~$1$ moves to the new upper-right corner and
  corner~$4$ becomes the upper-left one
  (\Cref{fig:literature-patch-rotation}(d)).
\end{enumerate}
Steps~(i) and~(ii) introduce checks with random first outcomes, and each is
followed by $d$ rounds, which keep the distance step by step (\Cref{sec:overview}); the contraction needs no such rounds, since the
measured data qubits fix the first outcomes of the new boundary checks. The
result is the rotated patch, with each corner advanced by one position
but the patch displaced by $h-d$ rows; we call steps~(i)--(iii) the
\emph{displaced rotation}. To return the patch to its original support, it
is measured for one round and moved back in two further steps, and we call
steps~(i)--(v) the \emph{rotation with return}:
\begin{enumerate}[label=(\roman*),resume]
  \item \emph{Regrowth.} The patch is extended upward by $h-d$ rows, with the
  added data qubits prepared in the $X$ basis, and measured for $d$ rounds
  (\Cref{fig:literature-patch-rotation}(e)).
  \item \emph{Second contraction.} The lower $h-d$ rows are measured in the
  $X$ basis, which leaves the rotated patch on the original support
  (\Cref{fig:literature-patch-rotation}(f)).
\end{enumerate}

\subsection{Logical Hadamard}
\label{sec:logical-hadamard}
\label{sec:translation-stage}

The two logical-Hadamard constructions of Ref.~\cite{geher2024error}
combine steps~(i)--(iii), with $h=2d$, with a logical $X/Z$ exchange. In the
time-like construction, the exchange is a transversal Hadamard layer, which
can be applied at any point of the deformation provided the subsequent steps
are replaced by their $X/Z$-conjugates. In the space-like construction, the
growth of step~(i) is performed in a domain-wall configuration, with the $X$-
and $Z$-type checks interchanged across the interface between the original
patch and the added half (\Cref{fig:patch-geometry}(c)). In both, the
exchange inverts the bulk chequerboard of the rotated patch relative to that
of the initial patch, and steps~(iv) and~(v) are replaced by three steps
that return the patch to its original support with the original
chequerboard:
\begin{enumerate}[label=(\roman*$'$), start=4]
  \item \emph{Regrowth}, as in step~(iv) with $X$ and $Z$ interchanged, but
  only to $h-1$ rows.
  \item \emph{Second contraction}, as in step~(v) with $X$ and $Z$
  interchanged, which leaves the patch one row below its original position.
  \item \emph{Translation}: a layer of SWAP gates that exchanges the roles of
  data and auxiliary qubits, one round of syndrome extraction, and a second
  SWAP layer, which together move the patch up by one row. Since the
  chequerboard alternates from row to row, this shift also restores the
  original chequerboard.
\end{enumerate}
The resulting patch coincides with the initial one, so that the exchange,
the rotation, and the translation together implement a logical Hadamard.

\section{Space-time picture of a patch deformation}
\label{sec:overview}

In the constructions of \Cref{sec:background}, every step that introduces
checks with random first outcomes, the growth~(i), the boundary
deformation~(ii), and the regrowth~(iv), is followed by $d$ rounds. A check with a random first outcome has no earlier outcome to be compared with, so that it cannot detect the errors that precede it; the $d$ rounds ensure that such undetected errors at one step cannot combine with those at the next into a logical error of fewer than $d$ faults. These rounds set the round count and volume of the constructions. We describe a deformation in space-time
to make this precise and to see how the same can be
achieved without them.

\begin{figure*}[t]
  \centering
  \includegraphics{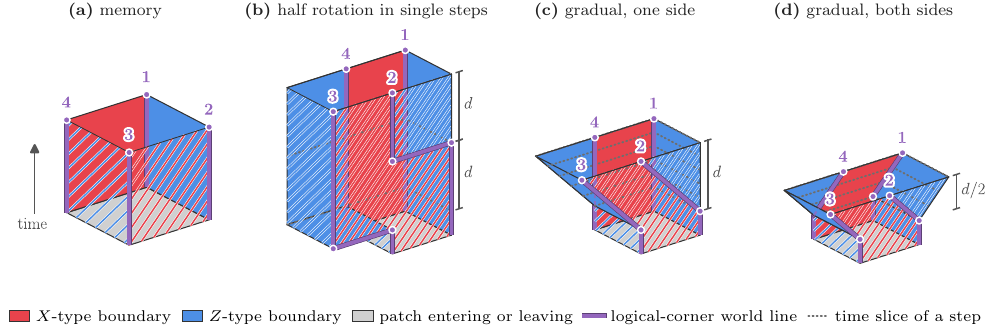}
  \caption{Space-time picture of a patch and of its deformations, with units, colours, and world lines as in \Cref{fig:highlight}, seen from the side of the right edge, with the walls facing the viewer drawn as thin lines along time in their colour and the top face as an outline. (a)~A patch held in memory for $d$ rounds, without deformation. (b)~The first
  half of the sequential rotation made in single steps: a growth by $d$ rows,
  whose face under the added region is a $Z$-type boundary in time, followed by $d$ rounds, then corner~$2$ moved to the middle of the right edge,
  followed by another $d$ rounds. (c)~The same deformation made gradually:
  the patch grows and corners~$2$ and $3$ descend by two rows every two rounds, so
  that the world lines are inclined and the corners reach the positions of
  (b) after $d$ rounds rather than $2d$. (d)~The first half of the balanced rotation, made gradually, in which the patch grows at both ends and corner~$2$ descends and corner~$4$ rises by two rows every two rounds, so that the two are level after $d/2$ rounds. (c) and (d) are drawn in the limit of large
  $d$, in which these steps, small relative to the patch size, merge into continuous
  world lines inclined by one row per round.}
  \label{fig:topological}
\end{figure*}

For this picture it suffices to consider data errors between rounds and flipped measurement outcomes, as in the phenomenological model. The circuits that measure the checks introduce further faults, which our circuit-level results include, most importantly the long and short hooks. Both are governed by the order of the two-qubit gates rather than by the motion of the corners and edges, so that, once a deformation is fixed in space-time, orienting them so that none shortens a logical error is a scheduling problem, which we address in
\Cref{sec:schedules}. Within the phenomenological model, the $X$ and $Z$
components of a data error are detected separately, by the $Z$- and $X$-type
checks, and a $Y$ error combines the two. Each component, like each flipped
measurement outcome, flips at most two detectors, each comparing the outcomes of a check in consecutive rounds, so that the faults are the edges of two detector graphs, one for each type of check, and a fault that flips a single detector of a graph is an edge to its boundary. The $Z$ components, detected by the $X$-type checks, form chains that end on $Z$-type
boundaries, and the $X$ components chains that end on $X$-type ones. Spatial boundaries lie at the
boundary segments of the patch, each of its own type, and a deformation adds
boundaries in time~\cite{gidney2022stability} wherever a detector is missing: a growth whose added
data qubits are prepared in the $Z$ basis creates a $Z$-type one under the
added region, and a contraction whose removed data qubits are measured in
the $X$ basis an $X$-type one (the coloured faces in time of
\Cref{fig:highlight,fig:topological}). The fault distance is the length of
the shortest chain, in either graph, between two boundaries that flips a logical observable.

Over the rounds, each boundary segment forms a wall of its type, on which
chains of that type end, and each logical corner a world line along which
walls of the two types meet (\Cref{fig:topological}(a)), as in the logical blocks of Ref.~\cite{bombin2023logical}. A growth extends
the walls over the added region, and a corner on the growing edge moves
with it, as corner~$3$ does in \Cref{fig:topological}(b); a corner that
moves along the boundary, as corner~$2$ does, changes the part
of the boundary it passes over from one type to the other, here from $X$-type to $Z$-type, and with it the wall above that part~\cite{brown2017poking}.

The established constructions reviewed in \Cref{sec:background} keep the distance step by step.
A growth or boundary deformation made between rounds $r-1$ and $r$ creates
a boundary in time at round $r$, where the checks it introduces have random
outcomes. Holding the patch for $d$ rounds puts the boundary of the next
step at round $r+d$, and a chain joining the two contains at least $d$
faults, since each fault flips detectors of at most two consecutive rounds;
a chain ending on spatial boundaries contains at least $d$ faults because
each patch has distance $d$. A contraction needs no such waiting rounds, since the
measured data qubits fix the first outcomes of the new boundary checks,
which joins its boundary in time to the new spatial boundary of the same
type.

These waiting rounds give distance-preserving deformations a time cost of $d$
rounds per step, but they are not necessary. A logical error joins two distinct
boundaries of the same type, and around the patch the boundaries of the two
types alternate, separated by the world lines of the logical corners. The
distance is therefore preserved, in the phenomenological model, as long as a deformation meets the following condition:
\begin{quote}
\emph{Separation condition.} Every chain of faults, data and measurement errors in any combination, that joins two space-time boundaries of the same type separated by the world lines of the logical corners contains at least $d$ faults.
\end{quote}
\noindent The condition does not refer to how close in time consecutive steps are, and since the world lines of the logical corners
delimit the boundaries, it is a condition on how the corners move. The waiting rounds enforce it one step at a time, by keeping the corners still for $d$ rounds after each move. The central observation of this work is that this is not needed, since the condition can also be met while the corners keep moving.

This is achieved by moving the logical corners while syndrome extraction continues, so that their world lines are inclined in space-time, as in the twist transport of Ref.~\cite{hirai2026spacetime} discussed in the Introduction. In \Cref{fig:topological}(c), the patch grows and corners~$2$ and $3$ descend by two rows every two rounds, so that the walls and the world lines are inclined by one row per round in the limit of large $d$, and the corners reach the positions of \Cref{fig:topological}(b) after $d$ rounds rather than $2d$. Corners~$2$ and~$4$ must both traverse a side edge, and if they move at the same time while the patch grows at both ends (\Cref{fig:topological}(d)), each needs to travel only half of the edge before they are level, which takes about $d/2$ rounds. \Cref{sec:protocol} describes rotations built from such moves.

\section{\texorpdfstring{Gradual patch rotations}{Gradual patch rotations}}
\label{sec:protocol}

A rotation preserves the distance as long as it meets the separation condition of \Cref{sec:overview}, and many motions of the logical corners do. We first derive the steps that the condition allows (\Cref{sec:distance}). These steps fix how fast each corner can move but leave free when the corners move, and every choice gives a rotation. Together these rotations form a family, which we present through two of its members, the sequential rotation, in which the corners move one at a time (\Cref{sec:gradual-rotation}), and the balanced rotation, in which they move together (\Cref{sec:balanced-rotation}), before describing the family as a whole (\Cref{sec:family-overview}). \Cref{sec:hadamard} completes all of them into logical Hadamards.

We start from the undeformed patch, with its logical corners numbered as in \Cref{sec:rotation-deformation}, and write $n=(d-1)/2$.
A deformation is a sequence of patches, each measured for a number of rounds, and the rotations that we consider are sequences in which every patch is a rectangle $d$ data qubits wide whose upper
and lower edges each carry a single boundary type, with corner~$4$ on the
left edge, corner~$2$ on the right edge, and corners~$1$ and~$3$ at opposite
corners of the rectangle. A rotation moves
corner~$2$ down the right edge, from the upper-right to the lower-right
corner of the support, and corner~$4$ up the left edge, from the lower-left
to the upper-left corner; at one point in between, a boundary exchange at
fixed support interchanges the types of the upper and lower edges, so that
corners~$1$ and~$3$ change sides. The patch grows while the corners approach each other's height
and contracts afterwards.

\subsection{Preserving the distance}
\label{sec:distance}

\begin{figure*}[t]
  \centering
  \includegraphics{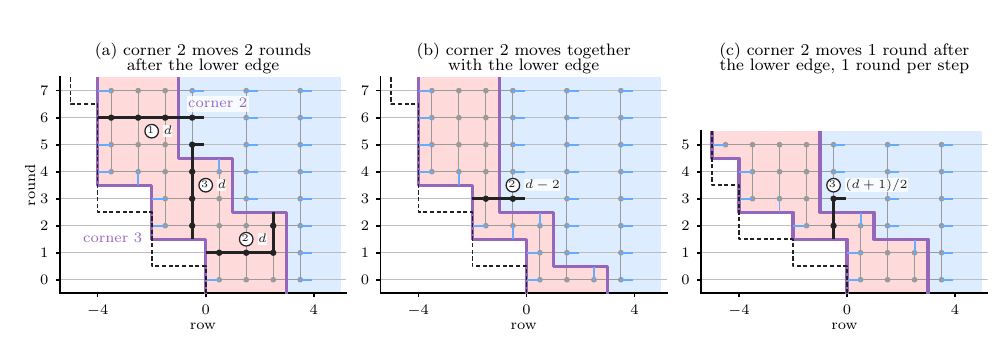}
  \caption{Detector graph of the phenomenological circuit of the sequential rotation (\Cref{sec:gradual-rotation}) at $d=5$ during its growth, computed from its detector error model and restricted to checks that detect $Z$ errors in the two columns next to the right edge, with each detector placed at its row and round. Nodes are detectors, horizontal edges data errors, vertical edges measurement errors, and blue ticks edges to a boundary; time runs upward, and the upper rows of the patch lie on the right, as seen from its right edge in \Cref{fig:topological}, numbered from $0$ at the lower row of the initial patch, negative below it; round~$0$ is the last round of the initial patch and round~$1$ the first round of the rotation. The dashed line is the lower edge of the patch measured in each round. The rows that a growth step adds yield their first detectors only in the round after the step, since their checks start with random outcomes, so that the lower boundary of the graph (purple) follows the dashed line one round later; the checks that a step of corner~$2$ removes yield their last detectors in the round before it. Between corners~$2$ and~$3$ (purple), the right edge is $X$-type (red); above corner~$2$ it is $Z$-type (blue), and below corner~$3$ the $Z$-type lower edge, with the faces in time under the rows that each growth adds, is the other boundary. A path that starts on a blue tick of one of the two boundaries and ends on a blue tick of the other is a logical error, whose weight is its number of edges; the chains drawn (black) have minimum weight, the circuit distance. (a)~Steps of two rows, two rounds apart, as in every gradual rotation of this work: chains within a patch~(1), across a step~(2), and over several steps~(3) all have $d$ faults. (b)~The lower edge moves in the same step as corner~$2$: chain~(2) has
  $d-2$. (c)~Consecutive steps one round apart: chain~(3) has $(d+1)/2$.}
  \label{fig:separation-chains}
\end{figure*}

The separation condition of \Cref{sec:overview} requires that
boundaries of the same type, which the world lines of the logical corners delimit, never come closer than $d$ in space-time. We now derive what this requires of the motion of the corners and edges, for chains within a single patch,
across a single step, and over several steps (\Cref{fig:separation-chains}), each of which can combine
data and measurement errors.

Within a single patch, the condition requires the segment between two
corners on the same side edge to span at least $d$ rows, chain~(1) in
\Cref{fig:separation-chains}(a), whereas corners on opposite sides are always
$d$ data qubits apart. Before the boundary exchange, the right edge below corner~$2$ and the left edge above corner~$4$ therefore each span at least $d$ rows, and after it those above corner~$2$ and below corner~$4$. At the exchange, both hold together, so that the patch extends at least $d-1$ rows beyond both corners, which lets corners $1$ and $3$ cross its whole width at once.

Across a single step, a chain can join a boundary of the new patch
to one of the old, chain~(2), for instance through data errors that
occur between the last round of one patch and the first round of the next. The position of a corner on one side of the transition must therefore lie at least $d$ rows from that of the edge that it faces on the other side, and an edge moves one step ahead of a corner
that approaches it and one step behind a corner that moves away from it.

Over several steps, a chain can join boundaries created at different
steps, running along the edge through data errors and in time through measurement errors, or in time alone, as chain~(3). A step of a corner or of a growing edge introduces checks with random first outcomes and creates a boundary in time,
under the added rows or along the segment that the corner passes, which must
stay at least $d$ from the boundaries of its type created before and after it, so that a step can be taken only once enough rounds have passed since
the previous one. In the gradual rotations, corners~$2$ and~$4$ move in steps of two
rows, the smallest that the alternating weight-two checks along an edge allow, the growing edges in steps of the same size, and consecutive steps
are separated by the two rounds for which each intermediate patch is measured. Each further step shortens a chain along the edge by two rows but
adds two rounds to it, so that chain~(3) is never shorter than chain~(2),
and the world lines of the corners are inclined by one row per round in the
limit of large $d$. A contraction creates no boundary in time
(\Cref{sec:overview}), and a contracting edge can move in by as many rows as the condition allows in a single step.

These choices are the tightest that the separation condition of \Cref{sec:overview} admits. An edge that moves
in the same step as the corner that approaches it leaves chain~(2) with $d-2$ faults (\Cref{fig:separation-chains}(b)), and consecutive steps separated by a single round leave chain~(3) with $(d+1)/2$ faults
(\Cref{fig:separation-chains}(c)). Larger steps of a corner remain possible, but only with correspondingly
longer pauses before and after each of them, as in the
established constructions, whose steps of $d$ rows are separated by $d$
rounds. The corners then move no faster on average, and the longer pauses
cost rounds and volume. A gradual rotation is therefore built from steps of two rows, each corner taking at most one step every two rounds, with each edge one step ahead of a corner that approaches it and one step behind a corner that moves away from it.

\subsection{\texorpdfstring{The sequential rotation}{The sequential rotation}}
\label{sec:gradual-rotation}

The simplest choice moves the corners one at a time, and it defines the sequential rotation. Corner~$2$ takes all of its $n$ steps of two rows before the boundary exchange and corner~$4$ all of its steps after it, so that the patch grows on one side only. Shown in \Cref{fig:gradual-rotation} for $d=5$, it
consists of five steps. Each patch produced by
steps~(i)--(iv) is measured for two rounds. The initial and final patches
are not part of the protocol, since their syndrome-extraction rounds
belong to the operations that precede and follow it. Added data qubits are
prepared in the $Z$ basis, the type of the lower boundary while the patch
grows, and removed data qubits are measured in the $X$ basis, the type of
the lower boundary while it contracts. The steps are:

\begin{figure}[t]
  \centering
  \includegraphics{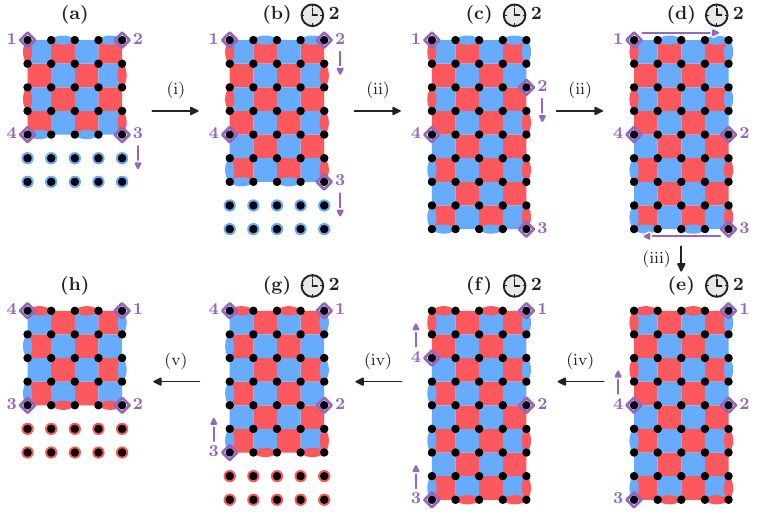}
  \caption{Sequential gradual rotation at distance $d=5$, for which $n=2$:
  (a) initial patch; (b) patch after the growth~(i); (c) and (d) patches
  after the two repetitions of step~(ii), in which corner~$2$ descends
  along the right edge; (e) patch after step~(iii); (f)
  and (g) patches after the two repetitions of step~(iv), in which
  corner~$4$ rises along the left edge; and (h) final patch after the
  contraction~(v), on the support of the initial patch. Round counts, colours, markers, arrows, and
  weight-one stabilizers are as in \Cref{fig:literature-patch-rotation}:
  the qubits reset in the $Z$ basis for the growth steps are drawn in (a)
  and (b), and the qubits measured in the $X$ basis by the contraction
  steps in (g) and (h).}
  \label{fig:gradual-rotation}
\end{figure}

\begin{enumerate}[label=(\roman*)]
  \item \emph{Growth.} The patch is extended downward by two rows.
  Corner~$4$ stays at its original position, so that the left edge acquires below
  it a $Z$-type segment, the type of the lower boundary, while corner~$3$
  moves down with the lower boundary (\Cref{fig:gradual-rotation}(b)).
  \item \emph{Descent of corner~$2$}, repeated $n$ times. Corner~$2$
  descends by two rows along the right edge, extending the $Z$-type upper
  segment of that edge, so that both side edges now carry a $Z$-type
  and an $X$-type segment. In the first $n-1$ repetitions, the patch is also
  extended downward by two rows, and corner~$3$ moves down with the lower
  boundary (\Cref{fig:gradual-rotation}(c)). After the last repetition, the patch
  has $2d-1$ rows, and corner~$2$ lies at the middle of the right edge,
  level with corner~$4$ (\Cref{fig:gradual-rotation}(d)).
  \item \emph{Boundary exchange.} At fixed support, the weight-two
  $Z$-type checks on the upper and lower edges are replaced by
  weight-two $X$-type checks on the adjacent chequerboard positions,
  so that the upper and lower edges become $X$-type
  (\Cref{fig:gradual-rotation}(e)). Corner~$1$ moves from the upper-left
  to the upper-right corner, and corner~$3$ from the lower-right to the
  lower-left corner.
  \item \emph{Ascent of corner~$4$}, repeated $n$ times. Corner~$4$ rises
  by two rows along the left edge, extending the $Z$-type lower segment
  of that edge. The first repetition leaves the support unchanged
  (\Cref{fig:gradual-rotation}(f)). In the remaining $n-1$ repetitions,
  the patch is also contracted by two rows from below, and corner~$3$
  moves up with the lower boundary. In the last repetition, corner~$4$
  reaches the upper-left corner, so that the left edge becomes entirely $Z$-type (\Cref{fig:gradual-rotation}(g)).
  \item \emph{Contraction.} The lower two rows are removed, together with
  the $X$-type lower segment of the right edge, so that corner~$2$
  becomes the lower-right corner of the patch, while corner~$3$ moves up with the lower boundary. The patch returns to the support of the initial patch (\Cref{fig:gradual-rotation}(h)).
\end{enumerate}
Each corner has advanced by one position, as a patch rotation requires. Corners $1$ to $4$ occupy the upper-right, lower-right,
lower-left, and upper-left corners of the rotated patch, which has $X$-type upper and lower edges and $Z$-type left and right edges and lies on the support of the initial patch, so that no return steps
are needed. The steps realize the offset between edges and corners that the distance requires (\Cref{sec:distance}): the lower edge takes its first step alone in step~(i), moves together with corner~$2$ in the first $n-1$ repetitions of step~(ii),
and leaves corner~$2$ to take its last step alone; after the exchange, corner~$4$ takes its first step alone in the first repetition of
step~(iv), and the lower edge follows one step behind it, taking its last
step alone in step~(v).

After the boundary exchange, step~(iii), the patch
(\Cref{fig:gradual-rotation}(e)) is invariant, check by check, under a half turn in the plane of the lattice about its central data qubit, which lies in its middle column and in the row of corners~$2$
and~$4$. This half turn swaps the upper and lower edges, the left and right edges, corners~$1$ and $3$, and corners~$2$ and $4$, so steps (iv) and (v) can be replaced by their counterparts under the half turn: corner~$2$ keeps descending while corner~$4$ stays in place, and the rows are removed from above rather than from below, again by measuring their data qubits in the $X$ basis. The rotated patch then ends on the lower
$d$ rows of the grown region, displaced downward by $\delta=d-1$ rows and sharing its upper row with the initial patch, as in the displaced rotation of
\Cref{sec:rotation-deformation} with $h=2d-1$, and with the same number of
rounds and the same volume as the sequential rotation itself.

\subsection{The balanced rotation}
\label{sec:balanced-rotation}

\begin{figure*}[t]
  \centering
  \includegraphics{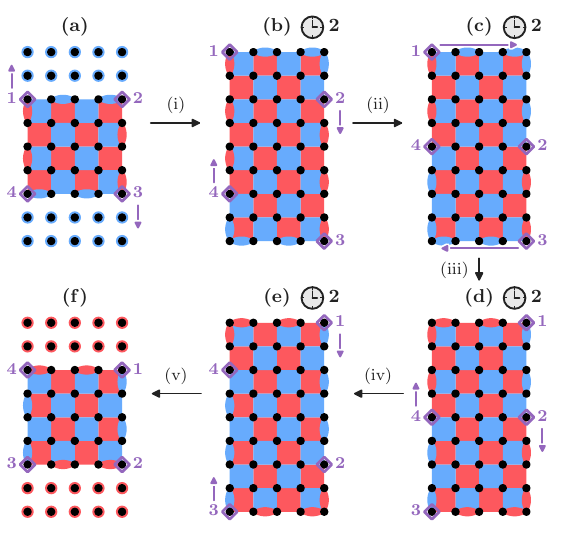}
  \caption{Balanced gradual rotation at distance $d=5$, for which $n=2$:
  (a)~initial patch; (b)~patch after the growth~(i), extended by two rows at
  each end; (c)~patch after step~(ii), in which corners~$2$ and~$4$ meet at
  the middle of the side edges; (d)~patch after the boundary exchange~(iii); (e)~patch
  after the contraction~(iv), in which corner~$2$ descends and corner~$4$
  rises; and (f)~final patch after step~(v), on the support of the initial
  patch. Conventions are as in \Cref{fig:gradual-rotation}.}
  \label{fig:balanced-rotation}
\end{figure*}

The sequential rotation moves corners~$2$ and~$4$ one after the other, so that each corner waits while the other traverses its side edge, and the rotation takes about $2d$ rounds. The balanced rotation removes this wait by moving the two corners at the same time. \Cref{fig:topological}(c) and~(d) show the gain in space-time, for the first half of each rotation, up to the boundary exchange. In~(c), the patch grows at one end while corner~$2$ alone descends, reaching the middle of the right edge after about $d$ rounds. In~(d), the patch grows at both ends while corner~$2$ descends and corner~$4$ rises, and the two are level after about $d/2$ rounds. In the balanced rotation, each corner thus completes half of its
displacement before the boundary exchange and half after it, or one step more than half for odd $n$, so that the
patch grows by $2\lceil n/2\rceil$ rows at each end and the two corners are level
at the boundary exchange for even $n$ and have passed each other by two rows for odd $n$. For even $n$, it consists of the following five
steps, shown in \Cref{fig:balanced-rotation} for $d=5$. Each patch produced
by steps~(i)--(iv) is measured for two rounds. Added data qubits are prepared in the $Z$ basis, the type of the upper and lower edges before the boundary exchange, and removed data qubits are measured in the $X$ basis, their type after it.

\begin{enumerate}[label=(\roman*)]
  \item \emph{Growth}, repeated $n/2$ times. The patch is extended by two
  rows at each end, and corner~$2$ descends and corner~$4$ rises by two
  rows, one repetition behind the lower and upper edges, respectively.
  \item The two corners complete their last move of the growth and meet at
  the middle of the side edges of a patch of $2d-1$ rows.
  \item \emph{Boundary exchange.} At fixed support, the weight-two checks on the upper
  and lower edges are replaced by weight-two checks of the other type on
  the adjacent chequerboard positions, and corners~$1$ and~$3$ change
  sides, as in step~(iii) of the sequential rotation.
  \item \emph{Contraction}, repeated $n/2$ times. Corner~$2$ descends and
  corner~$4$ rises by two rows, and the upper and lower edges each contract
  by two rows one repetition later.
  \item The last two rows at each end are removed, which leaves the rotated
  patch on the support of the initial patch.
\end{enumerate}
For odd $n$, both corners take $(n+1)/2$ steps before the boundary exchange and $(n-1)/2$ after it, so that the patch reaches $2d+1$ rows before the exchange and each edge already moves in by one step in the exchange patch (\Cref{sec:family}). Each corner has advanced by one position, as a patch rotation requires. The rotation takes $d+3$ rounds, about half as many as the sequential
rotation, with a largest patch of $d(2d-1)$ data qubits for even $n$ and $d(2d+1)$ for odd $n$, and needs $2\lceil n/2 \rceil$ free rows, about $d/2$, on both sides of the patch rather than $d-1$ on one
(\Cref{sec:family-bounds}). Its leading-order volume, $3d^3/2$, is a quarter of that of the rotation with return, and no rotation built from such patches, with steps of two rows separated by at least two rounds, has a smaller one, however these steps are timed (\Cref{sec:volume,sec:volume-bound}).

\subsection{A family of gradual rotations}
\label{sec:family-overview}

The sequential and balanced rotations of \Cref{sec:gradual-rotation,sec:balanced-rotation} use the same steps and differ only in when corners~$2$ and~$4$ take them. In the sequential rotation, corner~$2$ takes all of its $n$ steps while the patch grows and corner~$4$ all of its steps while the patch contracts, whereas in the balanced rotation each corner takes about half of its steps in each phase. Any other division gives a valid rotation as well. If corner~$2$ takes $n_2$ of its steps before the boundary exchange and corner~$4$ takes $n_4$, we denote the rotation by $R_{n_2,n_4}$. These rotations form a family, in which the sequential rotation is $R_{n,0}$ and the balanced rotation $R_{\lceil n/2\rceil,\lceil n/2\rceil}$. A member $R_{n_2,n_4}$ needs $2n_2$ free rows below the original support and $2n_4$ above it and takes $d+3+2|n_2-n_4|$ rounds, except $R_{n,n}$, which takes $d+1$ (\Cref{app:family}), so that the members trade the free space around the patch against rounds and volume. A rotation $R_{n_2,n_4}$ with $n_2+n_4<n$ is the time reverse of $R_{n-n_2,n-n_4}$, with the same rounds and volume and the free rows below and above the support exchanged. At the opposite extreme from the sequential rotation, the extended rotation $R_{n,n}$ moves both corners through all of their steps before the exchange, extends the patch by $d-1$ rows on both sides, and combines the exchange with the final contraction; it takes the fewest rounds, $d+1$, with a leading-order volume of $2d^3$. Together with the sequential and balanced rotations, it is the third member that we evaluate in \Cref{sec:numerics}. Its steps follow the same pattern, and \Cref{app:extended} describes them in full. In \Cref{app:family}, we define the family in full generality and derive the rounds, largest patch, and volume of each of its members.

\section{Gradual logical Hadamards}
\label{sec:hadamard}

\begin{figure}[!tb]
  \centering
  \includegraphics{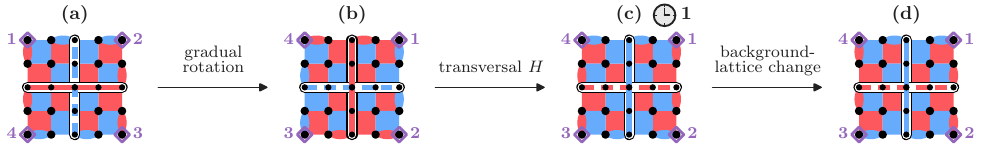}
  \caption{Completion of a gradual rotation into a logical Hadamard at
  distance $d=5$: (a)~the initial patch, as in \Cref{fig:gradual-rotation}(a); (b)~the final patch of every member of the family, as in
  \Cref{fig:gradual-rotation}(h) and \Cref{fig:balanced-rotation}(f), with every logical corner advanced by one position;
  (c)~the patch after the transversal Hadamard layer, with the boundary
  types of the initial patch and an inverted bulk chequerboard; and
  (d)~the patch after the background-lattice change, a single round of the
  hexagonal-connectivity circuit, which coincides with the initial patch (a). Conventions are as in
  \Cref{fig:gradual-rotation}. The thick
  lines are representatives of the two logical operators, drawn in the
  colour of their Pauli type; the solid one follows the logical operator that is $\bar X$ in (a), and the dashed one the operator that is $\bar Z$ in (a). The rotation turns their representatives by $90^{\circ}$ without changing their type, and the transversal layer exchanges their types, so that the $\bar X$ of (a) ends as $\bar Z$ in (d), and vice versa.}
  \label{fig:gradual-hadamard}
\end{figure}

Every member of the family ends on the rotated patch, either on the support of the initial patch (\Cref{fig:gradual-hadamard}(b)) or, for a displaced member, on a support shifted by $\delta$ rows (\Cref{app:family}). The completion into a logical Hadamard acts on this final patch alone, so that a single construction applies to every member. As in the constructions of \Cref{sec:logical-hadamard}, it combines the rotation with a logical $X/Z$ exchange and a background-lattice change. \Cref{fig:gradual-hadamard} follows this completion, from the initial patch~(a) to the rotated patch~(b) and on to the initial patch again~(d). We describe the exchange and the lattice change in turn, and then compare the rounds, space-time volume, and largest patch of the gradual rotations and logical Hadamards with those of the earlier constructions.

\subsection{\texorpdfstring{Transversal Hadamard layer}{Transversal Hadamard layer}}
\label{sec:gradual-hadamard}

For the logical $X/Z$ exchange, we use the time-like one of \Cref{sec:logical-hadamard}, a transversal Hadamard layer on all data qubits, which can be applied at any point of the deformation and so to every member. The space-like one, a domain wall introduced with the growth, requires the rotated patch to end on rows added during the growth, as in Ref.~\cite{geher2024error} with $h=2d$, and we do not consider it further. We apply the layer after the final contraction, so that the rotation itself is unchanged and the next round measures the $X/Z$-conjugates of the checks of the rotated patch. We describe the completion, here and in \Cref{sec:chequerboard}, for a member that ends on the support of the initial patch, and it applies in the same way, translated with the patch, to a displaced one. The rotated patch~(b) has $X$-type upper and lower edges and $Z$-type left and right edges, so the layer gives a patch with the boundary types of the initial patch~(c), but with an inverted bulk chequerboard. Every weight-four check has the type opposite to that of the initial patch on the same plaquette, and the weight-two checks occupy the complementary positions along each edge.

\subsection{In-place background-lattice change}
\label{sec:chequerboard}

After the transversal layer, the patch of \Cref{fig:gradual-hadamard}(c) differs from the initial patch only in its inverted bulk chequerboard. The constructions of \Cref{sec:logical-hadamard} restore the chequerboard
with steps~(iv$'$)--(vi$'$): a regrowth, a second contraction, and a one-row
translation with two layers of SWAP gates. We restore it in place, with one
round of the hexagonal-connectivity circuit of
Refs.~\cite{mcewen2023relaxing, gidney2024inplace}, which measures the surface code with every
qubit coupled to only three neighbours. Each round of that circuit inverts
the bulk chequerboard of the stabilizers on the data qubits, keeping the
support and the boundary types and moving the weight-two checks to the
complementary positions along each edge, so that the circuit returns to the
same stabilizers only every two rounds~\cite{mcewen2023relaxing}. A single
round therefore turns the patch of \Cref{fig:gradual-hadamard}(c) into the
initial patch, check by check and without moving any data qubit
(\Cref{fig:gradual-hadamard}(d)), and it leaves unchanged the logical
representatives, which the exchange has mapped onto representatives of the
opposite type. The exchange, the rotation, and this round together implement
a logical Hadamard, one round longer than the rotation itself, without the
regrowth, second contraction, and SWAP layers of the earlier constructions.

\subsection{Space-time volume, round count and largest patch}
\label{sec:volume}

We compare the constructions by three figures of merit: the space-time volume, the number of
syndrome-extraction rounds and the largest patch, which determines the maximum number of data qubits present at any time. All three figures of merit depend
only on the sequence of patches and on how long each is measured, not on the
circuits that measure the checks. The rounds of the initial and final
patches are not counted, and the data qubits added and removed are prepared
and measured within the counted rounds, so that they add no volume.
\Cref{tab:volume}, in the Introduction, lists the three quantities for the sequential, balanced, and extended rotations and for the earlier
constructions; their derivations are given in \Cref{sec:family-bounds}.

Against the earlier constructions, the sequential rotation halves the
leading-order volume term of the rotation onto the original support and of the logical
Hadamard, from $6d^3$ to $3d^3$, and reduces the number of rounds from about
$3d$ to about $2d$. The saving combines fewer rounds with a smaller patch on average, since the earlier constructions hold a patch of about $2d$ rows for about
$3d$ rounds, whereas the sequential rotation, whose patch grows and shrinks
in steps of two rows, holds patches of about $3d/2$ rows on average for about
$2d$ rounds (\Cref{fig:highlight}(a)), with the same largest patch of
$d(2d-1)$ data qubits. For the displaced rotation, the gain is smaller, as the leading-order volume term falls from $4d^3$ to $3d^3$ at the cost of two additional
rounds, so that the sequential rotation has the smaller volume for
$d\geq9$.

With free space on both sides of the patch, the balanced and extended
rotations go further. For $d\ge5$, the balanced rotation takes $d+3$ rounds, about half as many as the sequential rotation, and
reaches the smallest leading-order volume, $3d^3/2$, a quarter of that of the
earlier constructions, with a largest patch of $d(2d-1)$ data qubits for even $n$ and $d(2d+1)$ for odd $n$; it needs about $d/2$ free rows on each side rather than $d-1$ on one. The
extended rotation takes $d+1$ rounds, the fewest in the family, with a
leading-order volume of $2d^3$, a largest patch of $d(3d-2)$ data qubits, and $d-1$
free rows on each side. Its fewer rounds give it the smaller exact volume of
the two at $d=5$; from $d=7$ on, the balanced rotation has the smaller
one. Which member is preferable therefore depends on the free space around the
patch, on whether rounds or qubits are the scarcer resource, and on the
distance (\Cref{sec:applications}).

\section{Syndrome-extraction circuits}
\label{sec:schedules}

\begin{figure}[t]
  \centering
  \includegraphics{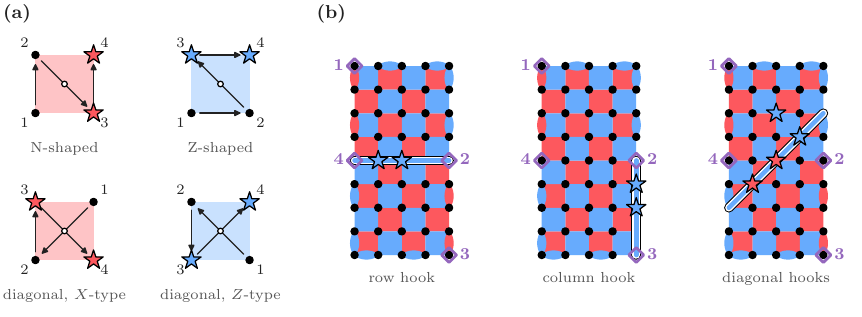}
  \caption{Long hook errors. (a)~Orders in which the auxiliary qubit (white) of a
  check can act on its data qubits: N- and Z-shaped (top), and two diagonal
  orders, of an $X$-type and a $Z$-type check, each the other reversed
  (bottom). A fault on the auxiliary qubit after the second gate
  spreads to the data qubits of gates $3$ and $4$ (stars, in the colour of
  the Pauli type of the error), which share a
  column, share a row, and lie at diagonally opposite corners, respectively. (b)~The last patch before
  step~(iii) at $d=5$ (\Cref{fig:gradual-rotation}(d)), whose two side edges
  are split: the middle row and the lower half of the right edge (outlined
  blue lines) are both minimum-weight representatives of its $Z$-type logical operator, so that a hook error along a row (stars) shortens the first and one along a column the second. A minimum-weight representative along a diagonal (right) runs through $X$-type checks: the diagonal hook of an $X$-type check lies on it but is an $X$ error (red stars), and that of a $Z$-type check (blue stars) has only one data qubit on it.}
  \label{fig:hook-mechanism}
\end{figure}

\begin{figure*}[t]
  \centering
  \includegraphics{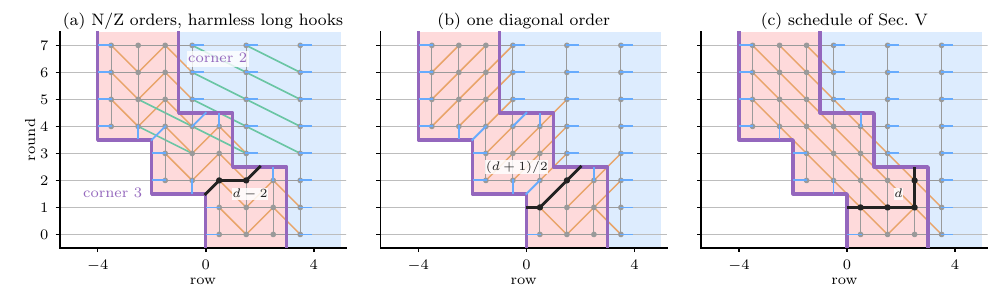}
  \caption{Long and short hooks in the circuit-level detector graph of the sequential rotation at $d=5$, projected as in \Cref{fig:separation-chains}, for three gate orders. Grey edges span a row or a round, orange edges a row and a round (short hooks), and green edges two rows and a round (long hooks). Blue ticks are edges to a boundary, as in \Cref{fig:separation-chains}. Edges to other columns and parts of decomposed faults are omitted, and the shortest logical error is drawn in black. The bottom row, round $0$, is the last round of the initial patch, which uses four-layer orders, so that its short hooks alternate.
  (a)~Four-layer N- and Z-shaped orders chosen patch by patch, so that the long hooks of each intermediate patch are harmless to its own minimum-weight logical operators and each patch alone has distance~$d$. The short hooks point both ways, but two of them at a transition, both oriented against the motion of corner~$2$ as in~(b), give, with a data error, a logical error of $d-2$ faults. (b)~One diagonal order for all the checks of each type: the long hooks no longer shorten a logical error, and the short hooks all run along one diagonal. Since a single order fixes this direction throughout every patch, it is against the motion of corner 2 at the right edge, where a chain of short hooks gives a logical error of $(d+1)/2$ faults. (c)~The schedule of
  \Cref{sec:schedule}, in which the two types exchange their orders in part of each patch: the short hooks follow the motion of the corners, and the shortest logical error has $d$ faults.}
  \label{fig:short-hook-graph}
\end{figure*}

The separation condition of \Cref{sec:overview} guarantees that a rotation has distance $d$ in the phenomenological model, in which each check is measured directly and the only faults are data errors and flipped outcomes. It does not cover the faults of the circuits that measure the checks, which this section addresses. In a circuit, each check $s$ is measured through an auxiliary qubit that acts on each data qubit
$q\in\operatorname{supp}(s)$, the set of data qubits on which $s$ acts, with one two-qubit gate, in layer $t_s(q)\in\{1,\ldots,L\}$ of the round, which contains $L$ layers of two-qubit gates. A schedule, the assignment of these layers, is valid if, for any two
checks $s\neq s'$ with shared data qubits $Q_{ss'}=\operatorname{supp}(s)\cap\operatorname{supp}(s')$,
\begin{gather}
  t_s(q)\neq t_{s'}(q) \quad \text{for all } q\in Q_{ss'}, \tag{a}\\
  \bigl|\{q\in Q_{ss'}: t_s(q)<t_{s'}(q)\}\bigr| \text{ is even if $s$ is
  $X$-type and $s'$ is $Z$-type}, \tag{b}
\end{gather}
so that no data qubit takes part in two gates of one layer, and each auxiliary qubit records the eigenvalue of its own check~\cite{tomita2014low,geher2024tangling}. The order of the
gates matters because of two kinds of fault that no single data or measurement error reproduces: one leaves errors on two data qubits, and the
other flips two different checks in consecutive rounds. A fault on an auxiliary qubit after its second gate spreads to the data qubits of its last two gates (\Cref{fig:hook-mechanism}(a)), which we call a \emph{long hook}. An error on a data qubit $q$ that arises between the gates of two checks of one type that act on $q$, from a fault on
either gate, on $q$ while it idles, or on a gate of $q$ with a check of the other type, is detected in that round by the check that acts later and in the following round by the one that acts earlier, which we call a \emph{short hook}. Both are present in every circuit, and the
schedule sets their orientation. \Cref{fig:short-hook-graph} shows them in
the detector graph of the sequential rotation for three gate orders. We discuss the two in turn and then give a schedule that orients both in every member of the family so as not to reduce the distance.

\subsection{Long hooks}
\label{sec:hooks}

A long hook is a single fault on an auxiliary qubit that propagates to errors on two data qubits of its check. When these two lie on a common minimum-weight representative of a logical operator, the logical error needs one fault fewer, and the circuit-level distance drops below $d$~\cite{tomita2014low}. The two errors of a hook can trigger detectors in consecutive rounds, but in a patch with boundaries the other errors of the chain can occur in the matching rounds, so that the chain still joins the two boundaries and is a logical error with fewer than $d$ faults.

Whether a long hook is aligned in this way depends on the shape of the patch. In the undeformed patch, every minimum-weight representative of a given logical operator joins the same two opposite edges and contains exactly one data qubit in each column between them (each row, for the other logical operator), whether it runs along a row, along a diagonal, or a mixture of the two. Long hooks of the checks of the same type oriented along columns (rows) therefore cover at most one data qubit of such a representative and are harmless, whereas long hooks along rows (columns)
would cover two of a representative along a row (column). Once corners~$2$ and~$4$ lie on the side edges, a logical operator has minimum-weight representatives that
cross the patch in two directions, along a row and along a column, as in \Cref{fig:hook-mechanism}(b), so that no single orientation of the long hooks along rows or columns is harmless to both.

Which data qubits a long hook covers is set by the last two gates of the order: two in a row, two in a column, or two on a diagonal of the plaquette. The number of layers limits the orders that conditions~(a) and~(b) admit.
With four, they admit only N- and Z-shaped orders (\Cref{fig:hook-mechanism}(a), top), whose long hooks lie along a row or a column, although the orders can differ between regions of a patch. The time-like logical Hadamard of Ref.~\cite{geher2024error}, for instance, switches
the orders of one type across a diagonal of its deformed patches. Spreading the gates of the same syndrome-extraction circuit over more layers admits more orders, among them orders whose last two gates lie on a diagonal. With five layers, a single check can take such an order if the checks around it take suitable ones, but the weight-four checks of one type cannot all take one, whatever orders the checks of the other type take and whichever layer each check leaves idle. This requires six layers, with which all the checks of both types can take diagonal orders.

A diagonal long hook is harmless to logical operators in every direction. Its two data qubits share no check of the other type, the type that detects their errors, whereas consecutive data qubits of a representative share such a check, so that the two are never consecutive on one. If a representative contains both, the part of it that runs from one to the other can be replaced by one or two data qubits of the same check, which gives a shorter representative of the same logical operator, so that no minimum-weight representative contains both. A representative along a diagonal, for instance, runs only through checks of the other type, whose diagonal long hooks are errors of the other Pauli type (\Cref{fig:hook-mechanism}(b), right). In a static patch, a diagonal long hook therefore never shortens a logical error. In the patches of the family, which change from round to round, the circuit-level distances of
\Cref{sec:schedule} show that diagonal long hooks do not shorten a logical error either.

\subsection{Short hooks}
\label{sec:short-errors}

The diagonal orders that make the long hooks harmless also fix the direction of the short hooks. A short hook is an error on a data qubit $q$ between the gates of two checks $A$ and $B$ of one type that act on it, with $A$ acting before $B$, so that it triggers the detector of $B$ in one round and that of $A$ in the next. In a static patch, it advances a chain between two boundaries by one step, as an error on $q$ between rounds does, whatever its direction.
In a gradual rotation, however, the boundaries move by two rows every two rounds
(\Cref{sec:distance}), and a short hook that steps one row towards a boundary and one round against its motion closes two units of their separation with a single fault. A single diagonal order for all the checks of a type orients all their short hooks the same way, and where this is against the motion of a boundary, they line up into a chain that halves the distance. In the sequential rotation of \Cref{fig:short-hook-graph}(b), with one diagonal
order per type, the short hooks point against the motion of corner~$2$, and the shortest logical error has $(d+1)/2$ faults.

At the transitions between patches, a short hook can moreover flip a single detector instead of two, since some checks are removed without a later detector and others are introduced with a random first outcome. If $B$ is removed after round~$r$ and acts on $q$ before $A$, or introduced in round~$r$ and acts on $q$ after $A$, the short hook flips only the detector of $A$ and
joins it to a boundary of the detector graph. This is harmless where errors
on a data qubit of $A$ already flip its detector alone, as at a logical corner; elsewhere, it is avoided if $A$ acts on $q$ before $B$ where $B$ is
removed and after it where $B$ is introduced. Making the long hooks harmless patch by patch is therefore not enough. With four-layer N- and Z-shaped orders chosen so that each intermediate patch alone has distance~$d$, two short hooks that each flip a single detector at a transition, both oriented against the motion of corner~$2$, complete, with a data error, a logical error of $d-2$ faults at $d=5$ (\Cref{fig:short-hook-graph}(a)).

\begin{figure*}[tp]
  \centering
  \includegraphics{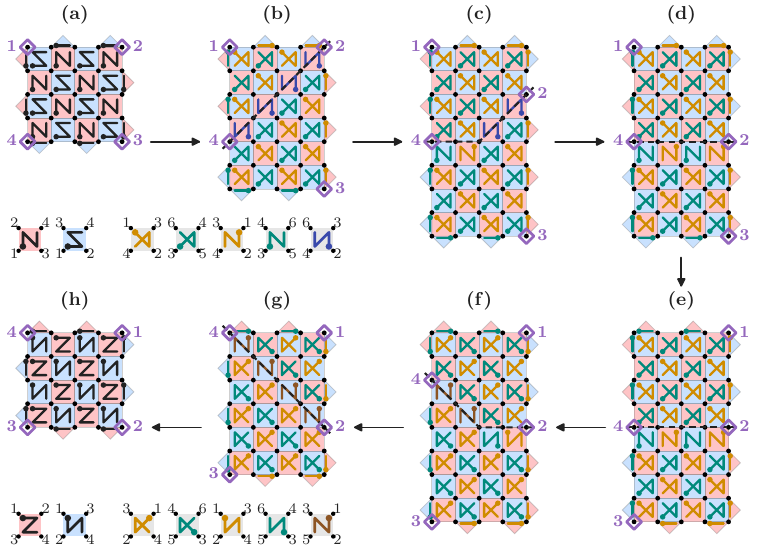}
  \caption{Gate orders of the schedule in each patch of the sequential
  rotation at $d=5$, with the panels as in \Cref{fig:gradual-rotation}. Each
  check contains the path through its data qubits in the order of its gates,
  starting at the dot and coloured by the layers that the order occupies;
  the orders are drawn below the patches that use them, with the layer of
  each gate at the corresponding corner. The four-layer patches (a) and (h)
  use N- and Z-shaped orders (black). In (b)--(g), the dashed line is the
  dividing path from corner~$4$ to corner~$2$; below it the $X$- and
  $Z$-type checks use the diagonal orders in layers $1$ to $4$ (orange) and
  $3$ to $6$ (teal), and above it they exchange them. The base orange order acts
  first on the NW and SE corners where the path rises or is horizontal,
  (b)--(e), and on the NE and SW corners where it falls, (f) and~(g); the
  base teal order is its reverse. Checks on a rising
  piece of the path use layers $2$, $3$, $4$, and $6$ (indigo), those on a
  falling piece layers $1$, $2$, $3$, and $5$ (brown), and those of the row
  just below a horizontal piece the orange and teal orders with their two
  upper gates exchanged.}
  \label{fig:schedule-orders}
\end{figure*}

\subsection{The schedule}
\label{sec:schedule}

A schedule that keeps the distance must therefore make the long hooks harmless and orient the short hooks so that none steps against the motion of a boundary, at the transitions between patches included. The schedule that we propose does both for every member of the family, and \Cref{fig:schedule-orders} shows it for the sequential rotation. It uses six layers, the fewest at which all the checks of a type can take a diagonal order. The $X$-type checks use a diagonal order in layers $1$ to $4$ and the $Z$-type checks its reverse in layers $3$ to $6$, the two
orders shown at the bottom of \Cref{fig:hook-mechanism}(a). Since these orders alone halve the distance (\Cref{sec:short-errors}), the two types exchange them in part of each patch, which reverses the short hooks there, according to a rule that depends only on the positions of corners~$2$ and~$4$, and so fixes the orders in every six-layer patch of every member.

The rule is set by a dividing path that joins corner~$4$ to corner~$2$
across the patch, the dashed line in \Cref{fig:schedule-orders}(b)--(g). The
path consists of a horizontal segment, which starts at the lower of the two
corners, and a segment at $45^{\circ}$, which joins it to the higher corner.
When the two corners are level, the path is a single horizontal line, as in
\Cref{fig:schedule-orders}(d) and~(e); when they are $d-1$ rows apart, the
full width of the patch, it is a single diagonal, as in
\Cref{fig:schedule-orders}(b) and~(g).
Below the path, the $X$- and $Z$-type checks use the two diagonal orders,
drawn in orange (layers $1$ to $4$) and teal (layers $3$ to $6$); above it,
they exchange them, which reverses the relative order of any two diagonal
neighbours of one type.

Which diagonal of the plaquette the base orange
order starts on depends on the direction of the path. Where the path rises from
corner~$4$ towards corner~$2$, or is horizontal
(\Cref{fig:schedule-orders}(b)--(e)), the base orange order acts first on the NW
and SE corners; where it falls (\Cref{fig:schedule-orders}(f) and~(g)), it
acts first on the NE and SW corners. Wherever the path has a diagonal piece,
the first two gates of the base orange order thus lie on the diagonal
perpendicular to it, and the base teal order is its reverse. The checks on the diagonal piece,
all of one type, use orders whose long hooks run along columns, indigo on a rising piece and brown on a falling one, and the checks of the row just below a horizontal piece
use the base orders with the gates on their two upper corners exchanged. The initial and final patches
(\Cref{fig:schedule-orders}(a) and~(h)) and the round that changes the
background chequerboard (\Cref{sec:chequerboard}) use four-layer schedules.

Exchanging the orders across the path orients the short hooks along the world lines of the corners (\Cref{fig:short-hook-graph}(c)). With this schedule, the rotation of every member $R_{n_2,n_4}$ has circuit-level fault distance $d$ in both memory bases, as we verify for all these members at every odd $d$ from $3$ to $11$, and for the sequential, balanced and extended rotations, together with the logical Hadamards built on them in the experiment of \Cref{fig:ler-experiments}, at every odd $d$ from $3$ to $17$.

The two additional layers of the schedule, the price of keeping the distance, lengthen every round of syndrome extraction, which increases the idle time of the data qubits and the duration of the rotation. A round takes six layers of two-qubit gates and one measurement and reset of the auxiliary qubits, against four layers and one measurement and reset in a four-layer schedule, so that the relative increase is small when the measurement and reset take much longer than a layer of two-qubit gates. On superconducting processors, for example, where they typically take more than ten times as long as a two-qubit gate~\cite{google2023suppressing, google2024below, kan2026demonstration}, a round is at most $14\%$ longer. This increase offsets part of the gain from the smaller number of rounds and space-time volume, which a four-layer schedule would keep in full, but the gain remains far larger, as \Cref{sec:numerics} shows. On hardware that can measure and reset auxiliary qubits while two-qubit gates act on other qubits, the additional layers can be avoided altogether. In \Cref{app:spaced}, we give a schedule in which all the gates of the $X$-type checks act in four layers and all those of the $Z$-type checks in four further layers, while the auxiliary qubits of the other type are measured and reset. Since the two types no longer share layers, condition~(b) holds automatically and the orders of this section fit in four layers per type. A round then takes as long as a four-layer round, provided the measurement and reset take at least four layers, as on the processors cited above. With this schedule, the sequential, balanced, and extended rotations keep the circuit-level fault distance $d$ in both memory bases in all the cases that we checked.

\section{Numerical results}
\label{sec:numerics}

\begin{figure}[t]
  \centering
  \includegraphics{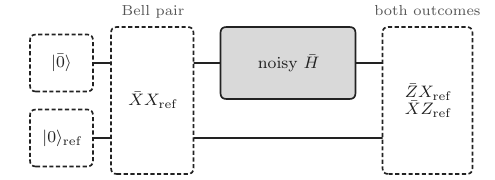}
  \caption{Experiment that characterizes a logical Hadamard $\bar H$. Ideal
  preparation of $\lvert\bar0\rangle\lvert0\rangle_{\mathrm{ref}}$ and an ideal
  measurement of $\bar X X_{\mathrm{ref}}$ prepare a logical Bell pair with a noiseless
  reference qubit $\mathrm{ref}$; the noisy logical Hadamard, which includes the rounds
  on the initial and final patches, acts on the patch; and an ideal
  measurement of $\bar Z X_{\mathrm{ref}}$ and $\bar X Z_{\mathrm{ref}}$ reads out both logical
  operators in the same shot. White boxes with dashed outlines are ideal and
  grey boxes noisy. The fraction of shots in which either outcome is wrong is
  the probability $\varepsilon$ of a logical error of any type in the noisy
  block alone.}
  \label{fig:ler-experiments}
\end{figure}

We evaluate the sequential, balanced, and extended rotations, each
completed into a logical Hadamard by the transversal Hadamard layer and the
background-lattice change
(\Cref{sec:gradual-hadamard,sec:chequerboard}). These logical Hadamards
implement the same operation on the same support as the time-like logical
Hadamard of Ref.~\cite{geher2024error}, which serves as our baseline. Because a logical Hadamard exchanges $\bar X$ and
$\bar Z$, we characterize it in an experiment that detects logical errors of
both types in the same shot, in which the patch forms a logical Bell pair with
a noiseless reference qubit $\mathrm{ref}$ (\Cref{fig:ler-experiments}). An ideal preparation leaves the
initial patch and $\mathrm{ref}$ stabilized by $\bar X X_{\mathrm{ref}}$ and
$\bar Z Z_{\mathrm{ref}}$. The logical Hadamard follows, with one round on the
initial patch before it and one on the final patch after it, and maps these
operators onto $\bar Z X_{\mathrm{ref}}$ and $\bar X Z_{\mathrm{ref}}$, which
commute and are both read out by an ideal measurement at the end. A logical
$\bar X$ error before (after) the Hadamard flips the second (first) outcome, a $\bar Z$ error the
first (second), and a $\bar Y$ error both, so that every type of logical error flips
at least one of the two outcomes.

Detectors at both ends compare the noisy check outcomes with their ideal
values, so that the experiment probes the logical Hadamard alone; the
circuits are compiled into native gates and simulated under the SI1000 noise
model~\cite{gidney2022benchmarking} with physical error rate $p$
(\Cref{app:methods-circuits}).

Using the schedule of \Cref{sec:schedule}, we construct the detector error
model of each experiment under the SI1000 noise model and verify with
Stim~\cite{gidney2021stim} that the sequential, balanced, and extended logical
Hadamards all preserve the full circuit-level distance $d$ at every odd
distance from $d=3$ to $d=17$.

At equal distance, we compare the gradual logical Hadamards with the
time-like one of Ref.~\cite{geher2024error}, with $h=2d$, by their logical
error probability $\varepsilon$, the probability that one execution ends with
a logical error of any type. In the experiment of
\Cref{fig:ler-experiments}, it is the fraction of shots in which either
readout is wrong. We simulate the
four constructions in this experiment, decode with
PyMatching~\cite{higgott2025sparse}, and collect at least $4000$ logical
errors for each construction, distance, and physical error rate, which bounds the relative standard deviation of every logical error probability by $1/\sqrt{4000}\approx1.6\%$
(\Cref{app:statistics}).

\begin{figure*}[t]
  \centering
  \includegraphics{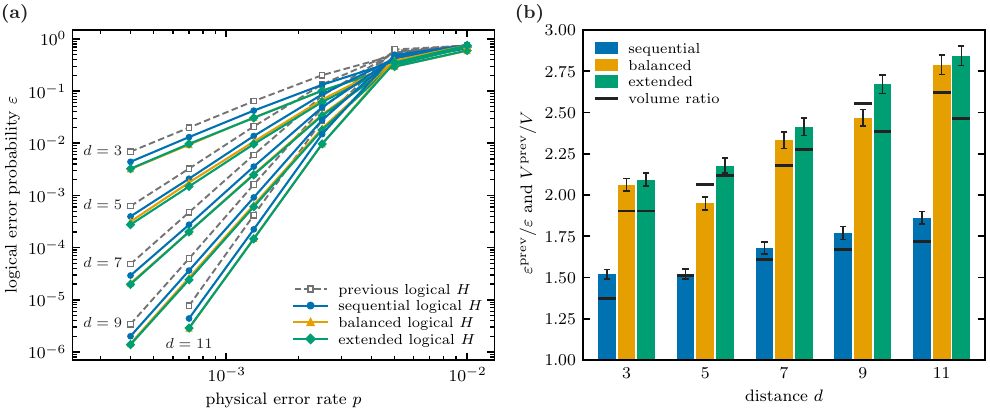}
  \caption{Logical error probabilities of the sequential (blue, circles),
  balanced (orange, triangles), and extended (green, diamonds) gradual logical
  Hadamards and of the time-like logical Hadamard of
  Ref.~\cite{geher2024error} with $h=2d$ (grey, dashed, open squares), under
  the SI1000 noise model with physical error rate $p$, measured with a
  noiseless reference qubit (\Cref{fig:ler-experiments}). (a)~Logical error
  probability $\varepsilon$, the fraction of shots with a logical error, with
  error bars of one binomial standard deviation. (b)~Ratio
  $\varepsilon^{\mathrm{prev}}/\varepsilon$ of the logical error probability
  of the time-like logical Hadamard to that of each gradual one at
  $p=1.3\times10^{-3}$ (bars, from $1$, with error bars of one
  standard deviation; \Cref{app:statistics}), and ratio $V^{\mathrm{prev}}/V$
  of their space-time volumes (black lines, \Cref{sec:volume}).}
  \label{fig:ler}
\end{figure*}

Every gradual logical Hadamard has a lower logical error probability than
the time-like one at every distance and at every simulated physical error rate up to
$5\times10^{-3}$, and the constructions nearly coincide at $p=10^{-2}$,
above threshold (\Cref{fig:ler}(a)). Since all four constructions have
fault distance $d$, their logical error probabilities scale with the same
power of $p$ well below threshold, and their ratio approaches a constant. We
find it nearly independent of $p$ below $p\approx3\times10^{-3}$, and
\Cref{fig:ler}(b) shows it at $p=1.3\times10^{-3}$
(\Cref{app:statistics}), from which the reductions quoted below are
computed. The reduction of the logical error probability grows with the distance, from $34\%$ at $d=3$ to $46\%$ at $d=11$ for the sequential
logical Hadamard, from $49\%$ at $d=5$ to $64\%$ at $d=11$ for the
balanced one, which coincides with the extended one at $d=3$, and from $52\%$ at $d=3$ to $65\%$ at
$d=11$ for the extended one. The extended logical
Hadamard is $8\%$ to $11\%$ lower than the balanced one at $d=5$, $7$, and $9$, and $3\%$ lower at $d=11$; at $d=3$ the two coincide.

In resource estimates, the logical error probability of a lattice-surgery
operation is commonly taken to be proportional to its space-time
volume~\cite{litinski2019game,beverland2022assessing}, since every block of
$d^3$ data-qubit rounds fails with about the same probability. Here, the
ratios of the logical error probabilities follow those of the space-time
volumes only approximately. They exceed the volume ratio at every distance
for the sequential and extended logical Hadamards, and for the balanced one at $d=3$ and $11$, and fall below it for the balanced one at $d=5,7$ and $9$. The leading-order coefficient $W$ of $\varepsilon\approx W p^{(d+1)/2}$, which we compute exactly up to $d=7$ (\Cref{app:methods-coefficient}), reproduces the measured ratios to within $3\%$ and shows where the failures lie. In the gradual logical Hadamards, $80$ to $85\%$ of $W$ comes from the original support, and the added rows, which hold $29$ to $43\%$ of the detectors, contribute at most $20\%$, so that the extended logical Hadamard, whose added rows hold the largest share of the detectors, gains more than its volume ratio, and the balanced one at $d=5$ to $9$, whose added rows hold about the smallest share, gains less.

\section{Applications}
\label{sec:applications}

Used in isolation, a gradual rotation reduces the round count and the
space-time volume of a single patch rotation or logical Hadamard
(\Cref{sec:volume}) and its logical error probability (\Cref{sec:numerics}).
The gains can be larger when several operations take place close to each
other. Since the gradual rotations acquire and release space two rows at a
time, and the rotation can be chosen to fit the free space on the two sides of the patch, operations that the earlier constructions must serialize, or separate by more free space, can overlap in time or be
merged. We illustrate this with two logical Hadamards that share a free region, the measurement of the outer-code checks of a yoked surface code,
and logical Hadamards on patches that are being moved.

\subsection{Two logical Hadamards that share a free region}
\label{sec:shared-region}

\begin{figure*}[t]
  \centering
  \includegraphics{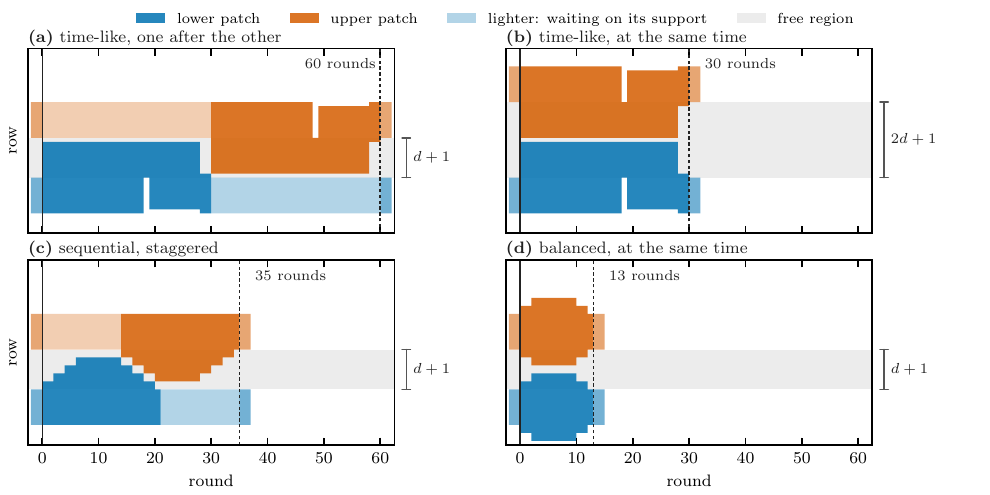}
  \caption{Logical Hadamards on two patches, one above the other, at $d=9$:
  the rows occupied by the lower (blue) and the upper (orange) patch in every
  round, lighter while a patch waits on its original support, and the free
  region between the two original supports (grey); the two rounds before the
  start (solid line) and after the end (dashed line) show the initial and
  final patches. (a)~Two time-like logical Hadamards of
  Ref.~\cite{geher2024error} ($h=2d$) in a free region of $d+1$ rows, one
  after the other, in $2(3d+3)$ rounds. (b)~The same two logical Hadamards at
  the same time, which requires a free region of $2d+1$ rows, in $3d+3$
  rounds. (c)~The sequential logical Hadamards, of $R_{0,n}$ (below) and
  $R_{n,0}$ (above), in a free region of $d+1$ rows, the second starting
  $d+5$ rounds after the first, in $3d+8$ rounds. (d)~The balanced logical
  Hadamards, of $R_{\lceil n/2\rceil,\lfloor n/2\rfloor}$ (below) and
  $R_{\lfloor n/2\rfloor,\lceil n/2\rceil}$ (above), in a free region of $d+1$
  rows, with $2\lceil n/2\rceil$ further free rows on the outer side of each
  patch, about as many as the additional rows of (b), at the same time, in $d+4$ rounds. }
  \label{fig:shared-region}
\end{figure*}

Consider two patches, one above the other, separated by a free region of
$d+1$ rows (\Cref{fig:shared-region}). This is the smallest region in which the time-like logical Hadamard of Ref.~\cite{geher2024error} can grow one patch by $d$ rows while keeping an unoccupied row between it and the other patch, so that the auxiliary qubits measuring the checks of the two patches do not coincide. This logical Hadamard occupies the grown rows from its growth until its translation stage
returns the patch to its original support. Two such Hadamards therefore cannot overlap in time within this region, and they run one after the other, in $2(3d+3)$ rounds
(\Cref{fig:shared-region}(a)), whereas running them at the same time requires a
free region of $2d+1$ rows (\Cref{fig:shared-region}(b)).

The gradual logical Hadamards remove this constraint in two ways. Without free
rows on the outer sides of the patches, the lower patch uses the sequential
rotation $R_{0,n}$, which grows upward, and the upper patch $R_{n,0}$. The
lower rotation releases the rows next to the upper patch first, as its upper
edge retreats behind corner~$2$, so that the upper logical Hadamard can start
$d+5$ rounds after the lower one rather than when it finishes. The two take
$3d+8$ rounds, within the same
$d+1$ rows in which the time-like logical Hadamards take $6d+6$, and close to
the $3d+3$ rounds that these need with a free region of $2d+1$ rows
(\Cref{fig:shared-region}(c)). Running the time-like logical Hadamards at
the same time costs $d$ additional free rows (\Cref{fig:shared-region}(b)).
With a similar budget placed on the outer sides of the two patches,
$2\lceil n/2\rceil$ rows each, $d-1$ in total for even $n$ and $d+1$ for odd
$n$, the lower patch uses
$R_{\lceil n/2\rceil,\lfloor n/2\rfloor}$, which grows by
$2\lfloor n/2\rfloor$ rows upward, and the upper patch
$R_{\lfloor n/2\rfloor,\lceil n/2\rceil}$, which grows by as many rows
downward. Together they use at most $d-1$ rows of the region, so that both
logical Hadamards run at the same time and take $d+4$ rounds for even $n$ and
$d+6$ for odd $n$, against $3d+3$ for the time-like ones
(\Cref{fig:shared-region}(d)). In every case one empty row separates the two patches
in every round, so that the two logical Hadamards act on disjoint qubits and
each keeps its fault distance.

\subsection{Yoked surface codes}
\label{sec:yoked}
\label{sec:yoked-codes}

\begin{figure*}[t]
  \centering
  \includegraphics{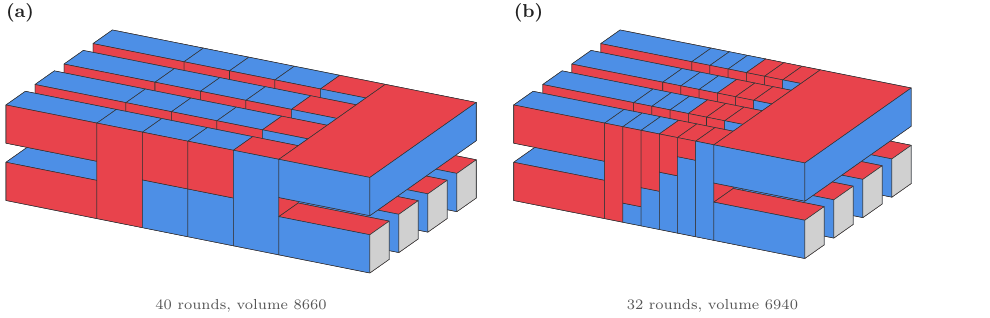}
  \caption{Space-time volume of the measurement of $\bar X^{\otimes m}$ and
  $\bar Z^{\otimes m}$ in a 1D yoked surface code with $m=4$ patches of
  distance $d=5$. Each patch is a box as long as the number of rounds
  for which it is measured, one round being drawn as long as one row of data
  qubits, with its walls coloured by boundary type as in
  \Cref{fig:highlight}; the faces where the footprint changes are coloured by
  the basis in which the data qubits are prepared or measured, except the
  initial and final faces of the data patches, which are grey, as the patches
  entering and leaving in \Cref{fig:highlight}, since the measurement is part
  of a longer computation. (a)~The
  construction of Ref.~\cite{gidney2023yoked}: the measurement of
  $\bar X^{\otimes 4}$ with the workspace below the patches, the rotation of
  every patch into the space that the workspace has freed, and the
  measurement of $\bar Z^{\otimes 4}$ with the workspace in the space that the
  patches have vacated. (b)~The merged gradual rotation
  (\Cref{app:yoked}), which replaces the lattice surgeries on the legs and the
  rotation by $d+1$ merged patches, each measured for two rounds; the outcomes
  of $\bar X^{\otimes 4}$ and $\bar Z^{\otimes 4}$ follow from the checks
  along the routing rows.}
  \label{fig:yoked-volume}
\end{figure*}

A yoked surface code~\cite{gidney2023yoked} concatenates surface-code
patches with a quantum parity-check code whose stabilizers are products of
logical operators of several patches. In a one-dimensional yoked code, the
$m$ patches of a row form, for even $m$, the $[[m,m-2,2]]$ code, whose stabilizers
$\bar X^{\otimes m}$ and $\bar Z^{\otimes m}$ are measured by lattice surgery
with a workspace patch below the row. In the construction of
Ref.~\cite{gidney2023yoked}, the two measurements take $8d$ rounds, of which
the rotation of every patch between them accounts for $2d$ and for a quarter
of the space-time volume (\Cref{fig:yoked-volume}(a) and \Cref{app:yoked}).
Our observation is that this construction is symmetric with respect to the
rotation. Each data patch and its piece of the workspace, the block of
$d\times d$ data qubits of the workspace directly below it with which the
lattice surgery merges it, exchange places. The rotation displaces the patch onto the rows of its piece, the workspace
of the second measurement takes the rows that the patch has vacated, and the
measurement of $\bar Z^{\otimes m}$ is the time reversal of that of
$\bar X^{\otimes m}$. A data patch, the routing row below it, and its piece
of the workspace thus act as a single merged patch of $2d+1$ rows that is
rotated in place, which is the setting of the balanced rotation (\Cref{sec:balanced-rotation}). We therefore rotate this merged
patch gradually, with its two side corners moving at the same time and
symmetrically about its centre. One descends from the upper end of its edge
while the other rises from the lower end of the opposite edge. The first patch of this
rotation is then the merged patch of the lattice surgery that measures
$\bar X^{\otimes m}$, and its last patch that of the lattice surgery that
measures $\bar Z^{\otimes m}$, so that both measurements take place within
the rotation. The
measurement of both stabilizers then takes $6d+2$ rounds rather than $8d$,
within the same $2d+1$ rows, and its volume tends to three quarters of that
of the earlier construction, $80\%$ of it for $m=4$ and $d=5$
(\Cref{fig:yoked-volume}(b)).

\begin{figure*}[t]
  \centering
  \includegraphics{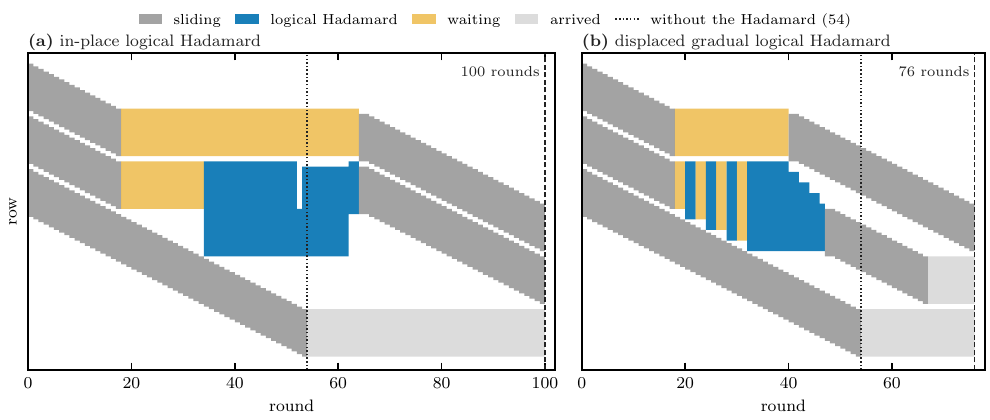}
  \caption{Rows occupied in every round by three patches moved together by $3d$ rows at $d=9$, with one empty
  row between neighbouring patches, the middle one receiving a logical
  Hadamard after $d$ rows.
  The patches are moved by the sliding circuits of
  Ref.~\cite{mcewen2023relaxing}, half a row in each round (grey), and wait
  on their rows when the next step would leave no empty row to a neighbour
  (yellow). (a)~The time-like logical Hadamard of
  Ref.~\cite{geher2024error}, performed in place (blue), whose stages occupy
  up to $2d$ rows for $3d+3$ rounds; since it returns to the rows that it
  leaves, no neighbour enters them in the meantime. (b)~The displaced gradual logical Hadamard, which
  moves the patch by $d-1$ rows while it rotates (blue). The dotted line marks
  the arrival of the patches without the logical Hadamard, after $54$ rounds.}
  \label{fig:convoy}
\end{figure*}

\subsection{Logical Hadamards on moving patches}
\label{sec:layouts}

In a large-scale computation, it can be necessary or advantageous to move
a patch between operations, for instance to bring it next to the patches
with which it interacts or to free the space that it occupies; in the FLASQ
cost model~\cite{huggins2025flasq}, the space around the patches is
reallocated fluidly. A patch can be moved without additional layers of
two-qubit gates or a loss of distance by the sliding circuits of
Ref.~\cite{mcewen2023relaxing}, which shift it by one row every two rounds, half a row in each round, as data and auxiliary qubits exchange roles. A gradual
rotation is itself a motion of the patch: the displaced sequential rotation
of \Cref{sec:gradual-rotation} moves the patch by $d-1$ rows in $2d+2$
rounds, nearly at the speed of sliding, and its logical Hadamard is completed
when it ends. A moving patch can therefore receive a logical Hadamard on the
way, whereas a logical Hadamard performed in place stops it, together with
every patch that follows it.

\Cref{fig:convoy} shows three patches moved together by $3d$ rows, with one empty row between neighbouring patches, the middle
one receiving a logical Hadamard after $d$ rows. Without the logical Hadamard, the patches arrive
after $6d$ rounds. With the time-like logical
Hadamard of Ref.~\cite{geher2024error}, which grows the patch by $d$ rows
towards the direction of motion, the middle patch waits for $2d-2$ rounds until
these rows are free, stops for $3d+3$ rounds, and the patch behind it waits
for $5d+1$ rounds; the patches arrive after $11d+1$ rounds, $5d+1$ more than without
the logical Hadamard, that is, after $100$ rounds and $46$ more at $d = 9$ (\Cref{fig:convoy}(a)). With the displaced gradual
logical Hadamard, the middle patch rotates while it moves. Since it grows by two rows every two rounds and the patch ahead slides by only one, it
waits for two rounds before each of its $(d-1)/2$ growth steps, $d-1$ rounds in all. The patch behind it waits for $2d+4$ rounds, and the patches arrive after $8d + 4$ rounds, $2d + 4$ more than without the logical Hadamard, that is, after $76$ rounds and $22$ more at $d=9$ (\Cref{fig:convoy}(b)).

\FloatBarrier

\section{Conclusion}
\label{sec:conclusion}

We have introduced a family of gradual patch rotations for the rotated
surface code. The patch is grown and contracted two rows at a time, and each
intermediate patch is measured for two rounds. The logical corners
advance with these steps while syndrome extraction continues, instead of being displaced within a single time slice and then held for $d$ rounds. The members differ in how the two corners
that traverse the side edges divide their displacements between the growth
and the contraction of the patch, and thereby trade the free space around
the patch against rounds and volume. The sequential rotation, which needs
free space on one side only, halves the leading-order volume of the rotation with
return. The balanced rotation attains the smallest leading-order volume in the
family, $3d^3/2$, a quarter of it, in about $d$ rounds, and no rotation built from such steps does better to leading order. The extended
rotation takes the fewest rounds, with a third of the leading-order volume. A transversal
Hadamard layer and one round of a hexagonal-connectivity circuit, which
changes the background chequerboard in place, complete each member into a
logical Hadamard. A six-layer schedule, set by a dividing path between
two logical corners, preserves the circuit-level fault distance $d$ in every case that we simulated, up to $d=17$.
Under the SI1000 noise model, the logical error probability of these logical
Hadamards is $34\%$ to $65\%$ lower than that of the time-like logical
Hadamard at $d=3$ to $11$, at a physical error rate of $p=1.3\times10^{-3}$.

The flexibility of the family makes it useful beyond a single logical
Hadamard, wherever operations compete for space or time. Since the gradual
rotations acquire and release space two rows at a time and can end on a
displaced support, logical Hadamards on neighbouring patches can share a free
region in which the earlier constructions must run one after the other. As
a routing step, the sequential rotation reorients a patch with half the
leading-order volume of the rotation with return. A gradual rotation merged with
lattice surgery shortens the measurement of both types of outer-code check of
a one-dimensional yoked surface code from $8d$ to $6d+2$ rounds, and a patch
that is being moved
can receive a logical Hadamard on the way instead of stopping for it.

Several questions remain open. Our schedule uses six layers of two-qubit
gates in every patch with logical corners on its side edges. A fully spaced schedule, which applies the gates of the two types in separate blocks of four layers, keeps the duration of a four-layer round where auxiliary qubits can be measured while gates act on others, and keeps the distance $d$ in all the cases that we checked (\Cref{app:spaced}). Whether an interleaved schedule with four or five layers exists, possibly with gate orders that change from round to round, remains an open question. At a larger scale, the choice
of the member, its timing, and its combination with lattice surgery and with
the motion of patches form a scheduling problem of their own. In a cost
model such as FLASQ~\cite{huggins2025flasq}, in which space is reallocated
fluidly, a compiler could select for every logical Hadamard the member and
the moment that fit the space released by neighbouring operations, and a
systematic method for doing so would quantify the gain over a complete
computation.

\begin{acknowledgments}
We thank Riverlane for giving us the space to explore these ideas, and Laura Caune, Gy\"{o}rgy Geh\'{e}r, Kiran Amin, and Marco Radaelli for helpful discussions and for reviewing the manuscript.
\end{acknowledgments}

\section*{Use of AI tools}
The authors conceived the idea of this work. A large language model (Claude, Anthropic) was used to generate the figures and to assist with the writing of the manuscript; the authors reviewed all of its output and take full responsibility for the content of the paper.

\clearpage
\appendix
\crefalias{section}{appendix}
\crefalias{subsection}{appendix}

\section*{Supplementary material}
\suppressfloats[t] % no figure above the heading on its page

\Cref{app:family} defines the family of gradual rotations, describes the extended rotation step by step, and derives the round
counts, largest patches, and volumes of the members of the family and of
the earlier constructions, and the lower bound on the leading-order volume. \Cref{app:spaced} gives a fully spaced schedule, in which the gates of the two types act in separate blocks of four layers.
\Cref{app:methods} describes the simulations of
\Cref{sec:numerics}: the circuits, the estimates of the logical error
probabilities and of their ratios, and the leading-order coefficient of the
logical error probability. \Cref{app:yoked} describes the measurement of the outer-code
checks of a one-dimensional yoked surface code with and without the merged
gradual rotation.

\section{The family of gradual rotations}
\label{app:family}

This appendix defines the family of gradual rotations of which the sequential and balanced rotations of \Cref{sec:gradual-rotation,sec:balanced-rotation} are members (\Cref{sec:family-overview}), describes step by step the member that takes the fewest rounds, the extended rotation, derives the rounds, largest patch, and volume of every member, and shows that no rotation built from such patches has a smaller leading-order volume than the balanced rotation.

\subsection{Definition of the family}
\label{sec:family}

\begin{figure*}[t]
  \centering
  \includegraphics{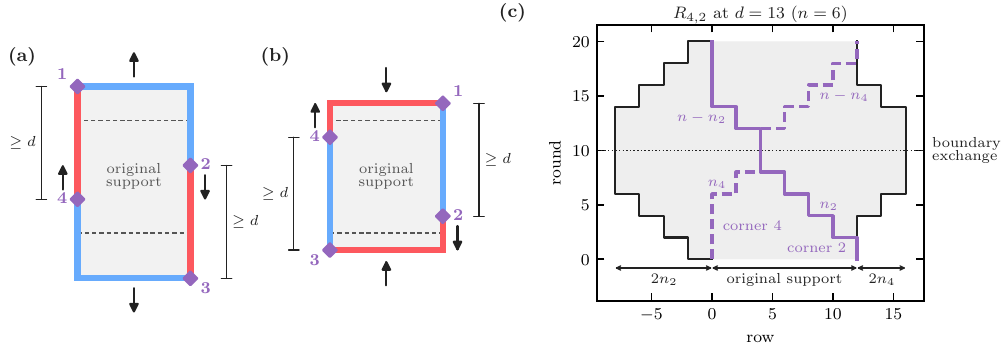}
  \caption{Definition of the family. (a)~A patch before the boundary
  exchange, with corner~$4$ on the left edge and corner~$2$ on the right; the
  segments marked $\geq d$ must span at least $d$ rows, and the arrows show the
  motion during the growth. (b)~A patch after the exchange, in which the
  upper and lower edges have changed type and corners~$1$ and~$3$ have
  changed sides; the edges now move inwards behind the corners. The dashed
  outline is the original support, and thick lines give the boundary types
  (red: $X$-type, blue: $Z$-type). (c)~Rounds, upward, against rows for $R_{4,2}$ at
  $d=13$, for which $n=6$: the lower and upper edges (black), corners~$2$
  (solid) and~$4$ (dashed), and the patch (grey).}
  \label{fig:family-template}
\end{figure*}

The rotations of the family are sequences of patches of the form described at the beginning of \Cref{sec:protocol} (\Cref{fig:family-template}(a) and~(b)), whose corners and edges move as \Cref{sec:distance} requires. The final
support is the original one or one displaced downward by $\delta$ rows, in
which case corner~$2$ travels $d-1+\delta$ rows and corner~$4$
$d-1-\delta$.

The condition of \Cref{sec:distance} thus fixes how the corners and edges move from one step to the
next, but not how the displacements of corners~$2$ and~$4$ are divided
between the growth and the contraction. When the patch returns to its
original support, $\delta=0$, each of the two corners travels $d-1$ rows, that is, $n$ steps, of which corner~$2$ takes $n_2$ before the boundary exchange and $n-n_2$ after it, and corner~$4$ takes $n_4$
before and $n-n_4$ after (\Cref{fig:family-template}(c)). We
denote this member by $R_{n_2,n_4}$, with integers $0\leq n_2,n_4\leq n$; members that end on a displaced support
are specified in the same way, with $\delta$ in addition.

Not all of these members need to be considered separately, since a
rotation $R_{n_2,n_4}$ can be transformed into a rotation $R_{n-n_2,n-n_4}$.
Its patches are taken in reverse order, reflected about the middle row of
the support, which keeps the initial and final patches on the support, and
their $X$- and $Z$-type checks are exchanged. Reversing the order turns the
growth into a contraction and vice versa, so that the steps that each
corner took after the boundary exchange are now taken before it. The
reflection then makes corner~$2$ descend and corner~$4$ rise again, and it exchanges the positions of corners~$1$ and~$3$, which we rename accordingly.
It also inverts the bulk chequerboard, since it maps each plaquette onto one
in the same column but in a row of the other parity, the support having an odd number of rows, and the exchange of
$X$ and $Z$ restores it, together with the boundary types of the initial
patch and the bases in which rows are added and removed. The result
is a valid protocol, since each patch keeps its distance, every
intermediate patch is still measured for two rounds, and the strings across
each transition are those of the original transition with the two patches
interchanged, so that an edge that followed a corner now moves ahead of it.
As the procedure changes neither the size of any patch nor the number of
rounds for which it is measured, the two rotations have the same number of rounds, the same largest patch, and the same volume, with the free rows below and above the support exchanged, and the same phenomenological fault distance. It thus suffices to consider the members in which the corners have reached or passed each other's height at the boundary exchange, since a member with $n_2+n_4<n$ is the time reverse of one with $(n-n_2)+(n-n_4)>n$, that is
\begin{equation}
  0\leq n_2,\,n_4\leq n, \qquad n_2+n_4\geq n,
  \label{eq:members}
\end{equation}
which leaves $(n+1)(n+2)/2$ members.

The numbers $n_2$ and $n_4$ do not yet fix when each step is taken, nor
where the edges lie. When
$n_2\neq n_4$, the corner that takes fewer steps before the exchange remains
in place during some of the steps of the other, and its steps can be placed
at any point of the growth; the same freedom arises in the contraction. We use this freedom to keep the patch as small as
the condition allows at every round, which minimizes the space-time volume and with it the number of locations at which faults can occur, and so the number of low-weight logical errors that contribute to the logical error probability (\Cref{sec:numerics}). The steps before the exchange are taken
as late as possible, so that both corners arrive at the exchange together, and both corners start at once after it, so that the added rows are acquired
as late and released as early as possible. Each edge lies as close to the
original support as the condition allows. During the growth, it moves out one step ahead of the corner that approaches it, and from the exchange on, it lies one step behind the corner that it faces, in the current patch and in
the previous one, until it reaches the final support. When the corners have passed each other's height at the exchange, $n_2+n_4>n$, each edge
therefore moves in by $n_2+n_4-n$ steps at once already in the exchange patch, which a
contracting edge can do. Taking the steps before (after) the exchange earlier (later) keeps the distance and the number of rounds, but holds the added rows for longer and so increases the volume. More generally, among the placements of a member that satisfy the condition, with no corner moving by more than one step per patch and the edges moving by any amount, an exhaustive search finds none that takes fewer rounds and none with as many rounds and a smaller volume, for every member up to $d=13$. The placement is symmetric under the time reversal above, and with it every member has fault distance $d$ in the phenomenological noise model, also when it ends on a displaced support.

\begin{figure*}[t]
  \centering
  \includegraphics{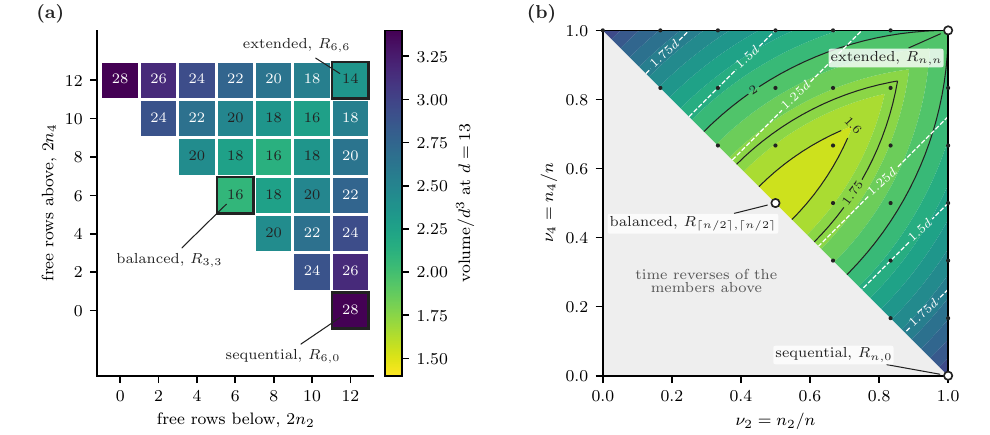}
  \caption{The members of the family. (a)~Every member $R_{n_2,n_4}$ at $d=13$,
  placed by the free rows that it needs below ($2n_2$) and above ($2n_4$) the
  original support, coloured by its space-time volume in units of $d^3$ and
  labelled with its number of rounds; the sequential, balanced, and extended
  rotations are outlined. (b)~The same to leading order in $d$, with
  $\nu_2=n_2/n$ and $\nu_4=n_4/n$ (dots: the members at $d=13$): contours of the volume
  of \Cref{eq:family-volume} in units of $d^3$ (solid) and of the number of
  rounds, $(1+|\nu_2-\nu_4|)\,d$ (\Cref{eq:family-rounds}; dashed). The grey region
  $\nu_2+\nu_4<1$ holds the time reversal of the members above it, with the
  same rounds and volume and the free rows exchanged (\Cref{sec:family}).}
  \label{fig:family-tradeoffs}
\end{figure*}

With the steps placed in this way, the cost of a rotation $R_{n_2,n_4}$
follows from counting the patches of which it is composed, each intermediate patch being measured for two rounds; we summarize the count here
and give it in full in \Cref{sec:family-bounds}. The two corners $2$ and $4$ move in the same patch whenever both have steps left, so that $\max(n_2,n_4)$
patches move one of them before the exchange and $\max(n-n_2,n-n_4)$ after it,
$n+|n_2-n_4|$ in all. Two further patches move either of them: the first patch of the growth, in which the edge takes its first step ahead of the corner that approaches it, carrying only the corner at its end, and the boundary exchange. The rotation therefore takes $2(n+|n_2-n_4|+2)=d+3+2|n_2-n_4|$ rounds,
except $R_{n,n}$,
which takes $d+1$ because it combines the boundary exchange with the final contraction. Its largest patch is the last one before the boundary exchange, which extends $2n_2$ rows below the original support and $2n_4$ above it and so has
$d+2(n_2+n_4)$ rows; these are also the free rows that the rotation needs on
the two sides of the support. To leading order in $d$, its volume follows from integrating the height of the patch over time as the corners and edges move
(\Cref{eq:family-volume}). \Cref{fig:family-tradeoffs} shows these quantities
for every member: the free rows on the two sides of the patch trade against
rounds and volume.

Within this trade-off, we consider three members in detail, whose space-time volumes are drawn in \Cref{fig:highlight}:
\begin{itemize}
  \item \emph{The sequential rotation}, $R_{n,0}$, moves corner~$2$ through all of its $n$ steps before the exchange and corner~$4$ through all of its steps after it, so that the patch grows on one side only; it takes about $2d$ rounds, has a leading-order volume $3d^3$, and is presented in detail in \Cref{sec:gradual-rotation}.
  \item \emph{The balanced rotation}, $R_{\lceil n/2\rceil,\lceil n/2\rceil}$, splits the steps of each corner as equally as possible between the growth and the contraction and gives both corners the same split, so that they always move in the same patches: each corner takes $n/2$ steps before the exchange and $n/2$ after it for even $n$, and $(n+1)/2$ before and $(n-1)/2$ after it for odd $n$. It takes $d+3$ rounds and attains the smallest leading-order volume, $3d^3/2$, which bounds to leading order every rotation built from such patches with the same steps, of two rows separated by at least two rounds, however these steps are timed (\Cref{sec:volume,sec:volume-bound}). For odd $n$, giving the two corners different splits, as in $R_{(n-1)/2,(n+1)/2}$, would leave each corner in place during one patch in which the other moves, and the rotation
  would take $d+5$ rounds.
  \item \emph{The extended rotation}, $R_{n,n}$, moves both
  corners through all of their $n$ steps before the exchange, extends the patch by $d-1$ rows on both sides,
  and combines the exchange with the final contraction; it takes the fewest
  rounds, $d+1$, with leading-order volume $2d^3$.
\end{itemize}

The balanced and extended
rotations are described step by step in \Cref{sec:balanced-rotation} and \Cref{app:extended}.

\subsection{The extended rotation}
\label{app:extended}

\label{sec:extended-rotation}
\begin{figure*}[t]
  \centering
  \includegraphics{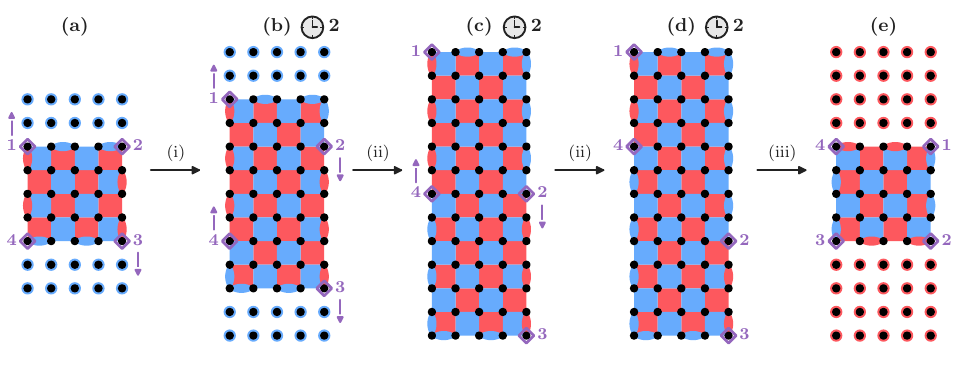}
  \caption{Extended gradual rotation at distance $d=5$, for which $n=2$:
  (a)~initial patch; (b)~patch after the growth on both sides~(i); (c)
  and~(d)~patches after the two repetitions of step~(ii), in which
  corner~$2$ descends along the right edge and corner~$4$ rises along the
  left edge, the first repetition also growing the patch on both sides; and
  (e)~final patch after the contraction on both sides~(iii), on the support
  of the initial patch. Round counts, colours, markers, arrows, and weight-one
  stabilizers are as in \Cref{fig:gradual-rotation}: the qubits reset in the
  $Z$ basis for the growth steps are drawn in (a) and (b), and the qubits
  measured in the $X$ basis by the contraction in (e).}
  \label{fig:extended-rotation}
\end{figure*}

The extended rotation, the member $R_{n,n}$ of the family, moves
corners~$2$ and~$4$ at the same time, each completing its whole
displacement before the boundary exchange, so that the patch grows by $d-1$
rows at each end and the boundary exchange coincides with the final
contraction. It consists of the following three steps, shown in
\Cref{fig:extended-rotation} for $d=5$. Each patch produced by steps~(i)
and~(ii) is measured for two rounds. Added data qubits are prepared in the
$Z$ basis and removed data qubits are measured in the $X$ basis, the types of
the upper and lower edges before and after the boundary exchange.

\begin{enumerate}[label=(\roman*)]
  \item \emph{Growth on both sides.} The patch is extended upward and
  downward by two rows each. Corners~$2$ and~$4$ stay at their positions,
  so that the right edge acquires above corner~$2$, and the left edge below
  corner~$4$, a $Z$-type segment, the type of the upper and lower
  boundaries, while corners~$1$ and~$3$ move with the upper and lower
  boundaries. Both side edges then carry a $Z$-type and an $X$-type segment
  (\Cref{fig:extended-rotation}(b)).
  \item \emph{Descent of corner~$2$ and ascent of corner~$4$}, repeated $n$
  times. Corner~$2$ descends by two rows along the right edge, extending the
  $Z$-type upper segment of that edge, and corner~$4$ rises by two rows
  along the left edge, extending the $Z$-type lower segment of that edge.
  In the first $n-1$ repetitions, the patch is also extended upward and
  downward by two rows each, and corners~$1$ and~$3$ move with the upper
  and lower boundaries (\Cref{fig:extended-rotation}(c)). The last
  repetition leaves the support unchanged: the patch has $3d-2$ rows,
  corner~$2$ lies on the right edge level with the lower row of the initial
  patch, and corner~$4$ on the left edge level with its upper row
  (\Cref{fig:extended-rotation}(d)).
  \item \emph{Contraction on both sides.} The upper and lower $d-1$ rows are
  removed in a single step, together with the $X$-type upper segment of the
  left edge and the $X$-type lower segment of the right edge, so that
  corners~$4$ and~$2$ become the upper-left and lower-right corners of the
  patch, while corners~$1$ and~$3$ move to its upper-right and lower-left
  corners. The patch returns to the support of the initial patch, with $X$-type upper and lower edges and $Z$-type left and right edges (\Cref{fig:extended-rotation}(e)).
\end{enumerate}
Its time reverse, $R_{0,0}$ (\Cref{sec:family}), instead grows the patch to its full size in a single step and then reduces it gradually.
Corners~$2$ and~$4$ move monotonically, by $d-1$ rows each, during the
growth, and corners~$1$ and~$3$ change sides in the single step~(iii). Each
corner has advanced by one position, as a patch rotation requires. The
rotation takes $d+1$ rounds, the fewest in the family, with a largest patch
of $d(3d-2)$ data qubits, and needs $d-1$ free rows on both sides of the
patch (\Cref{sec:family-bounds}).

\subsection{\texorpdfstring{Rounds, largest patch, and volume}{Rounds, largest patch, and volume}}
\label{sec:family-bounds}

This subsection derives the round count, largest patch, and volume of the
members of the family summarized in \Cref{sec:family} and of the earlier
constructions of \Cref{sec:background}.

Every member consists of three stages: a growth, in which corners~$2$
and~$4$ take $n_2$ and $n_4$ of their steps while the patch is enlarged; the
boundary exchange; and a contraction, in which they take the remaining
$n-n_2$ and $n-n_4$ steps while the patch is reduced, ending with the final
contraction onto the final patch. Since every intermediate patch is measured
for two rounds, the number of rounds is twice the number of intermediate
patches, which we count stage by stage. The growth produces
$\max(n_2,n_4)+1$ patches: one for each step of the corner with more steps
to take, and one more because the edge that this corner approaches starts
moving one step before it (\Cref{sec:family}). The boundary exchange
produces one patch. The contraction produces $n-\min(n_2,n_4)$ patches, one
for each step of the corner with more steps remaining, since the edge that
follows it takes its last step in the final contraction. The member
$R_{n_2,n_4}$ therefore takes
\[
  2\bigl[(\max(n_2,n_4)+1)+1+(n-\min(n_2,n_4))\bigr] = d+3+2|n_2-n_4|
\]
rounds, except the extended rotation $R_{n,n}$, which takes $d+1$ because it
combines the boundary exchange with the final contraction. The patch is
largest in the last patch before the boundary
exchange, where it has grown by $2n_2$ rows below the
original support and $2n_4$ rows above it, so that it has $d+2(n_2+n_4)$ rows and
needs $2n_2$ and $2n_4$ free rows on the two sides.

The exact volumes of \Cref{tab:volume} follow by summing the heights of
the patches. In the sequential rotation of \Cref{sec:gradual-rotation}, the $d+1$ patches
produced by steps~(i)--(iv) are measured for two rounds each, which gives
$2d+2$ rounds. The patches are $d$ data qubits wide, and their heights
$H_\ell$, $\ell=1,\ldots,d+1$, are $d+2,d+4,\ldots,2d-1$ during the growth,
$2d-1$ twice more at full height, and $2d-1,2d-3,\ldots,d+2$ during the
contraction, so that $\sum_\ell H_\ell = 2 \bigl[(d+2) + (d+4) +\cdots+(2d-1)\bigr] + 2(2d-1) =
d(d-1) + 2(2d-1) + 4 \bigl[ 1 + 2 + \cdots + (d-1)/2 \bigr] = (3d^2+6d-5)/2$. Since patch~$\ell$ has
$dH_\ell$ data qubits and is measured for two rounds, the volume of the
rotation is
\[
  V^{\mathrm{seq}}_{\mathrm{rot}} = \sum_{\ell=1}^{d+1} 2\,dH_\ell = d\,(3d^2+6d-5)
  = 3d^3+6d^2-5d.
\]
The logical Hadamard of \Cref{sec:hadamard} adds one round on a
patch of $d^2$ data qubits, which gives $2d+3$ rounds and
\[
  V^{\mathrm{seq}}_{H} = 3d^3+7d^2-5d.
\]
For the other members, summing the heights of the patches in the same way
gives the volumes of \Cref{fig:family-tradeoffs}(a). In the balanced rotation
of \Cref{sec:balanced-rotation}, for instance, the patches grow and shrink
at both ends, and the sum gives, for even $n$,
\[
  V^{\mathrm{bal}}_{\mathrm{rot}} = \frac{3d^3+16d^2-11d}{2}
\]
over $d+3$ rounds, and $V^{\mathrm{bal}}_{\mathrm{rot}}=(3d^3+16d^2-7d)/2$ over
$d+3$ rounds for odd $n$. Its logical Hadamard adds the same round on $d^2$
data qubits, which gives $d+4$ rounds and
\[
  V^{\mathrm{bal}}_{H} = \frac{3d^3+18d^2-11d}{2}
\]
for even $n$, and $d+4$ rounds and $(3d^3+18d^2-7d)/2$ for odd $n$. The
extended rotation of \Cref{app:extended} has $n+1=(d+1)/2$ intermediate
patches, against $d+1$ for the sequential rotation, which gives $d+1$
rounds. Their heights are $d+4,d+8,\ldots,3d-2$ during the growth and $3d-2$
once more at full height, so that
\[
  V^{\mathrm{ext}}_{\mathrm{rot}} = 2d^3+5d^2-5d,
\]
and its logical Hadamard, with the same additional round on $d^2$ data
qubits, takes $d+2$ rounds and
\[
  V^{\mathrm{ext}}_{H} = 2d^3+6d^2-5d.
\]

For the rotation with return of \Cref{sec:patch-rotation}, with
$h=2d-1$, steps~(i), (ii), and~(iv) are each followed by $d$ rounds on a
patch of $d(2d-1)$ data qubits, and the rotated patch is measured for one
round before the regrowth. This gives $3d+1$ rounds and a volume
$3d\cdot d(2d-1)+d^2=6d^3-2d^2$. Without the return, the contraction~(iii)
produces the final patch, so that the displaced rotation takes $2d$ rounds
and a volume $2d\cdot d(2d-1)=4d^3-2d^2$. For the time-like logical Hadamard of
Ref.~\cite{geher2024error}, with $h=2d$, steps~(i) and~(ii) are followed
by $d$ rounds on patches of $2d^2-1$ and $2d^2$ data qubits, the first of
which leaves out one corner qubit; the contracted patch is measured for
one round; the regrowth~(iv$'$) is followed by $d$ rounds on $d(2d-1)$
data qubits; the patch one row below its original position is measured
for one round; and one round is performed between the two SWAP layers.
This gives $3d+3$ rounds and a volume $6d^3+2d^2-d$. The space-like
logical Hadamard of Ref.~\cite{geher2024error} measures the same patches
for the same numbers of rounds, since its domain wall takes the place of
the transversal Hadamard layer without changing the support of any patch,
and therefore has the same round count and volume.

\begin{figure}[t]
  \centering
  \includegraphics{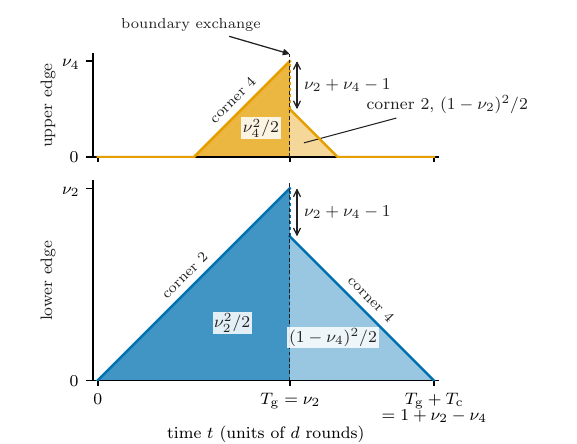}
  \caption{Areas that make up the leading-order volume of
  \Cref{eq:family-volume}, for any $\nu_2>\nu_4$ with $\nu_2+\nu_4>1$ (for $\nu_4>\nu_2$ the two
  edges exchange roles), with heights in units of $d$ rows and time in units
  of $d$ rounds, drawn to the same scale: every moving edge advances by one
  row per round and so has slope~$1$.
  The height of the patch is the original height $1$ (not drawn) plus the
  excursions of its lower and upper edges beyond the original support, and
  the shaded area under each edge is its contribution to the volume.
  During the growth, the lower edge moves out with corner~$2$ and the upper
  edge with corner~$4$, each adding a triangle. After the boundary exchange
  (dashed line), each edge moves in at once by $\nu_2 + \nu_4 - 1$, to $d$ rows from the corner that it faces, and then the upper edge moves in with corner $2$ and the lower edge with corner $4$, each adding a triangle until it reaches the original support.}
  \label{fig:family-volume-areas}
\end{figure}

For a general member $R_{n_2,n_4}$, the exact volume is a lengthy expression
in $n_2$, $n_4$, and $d$, so we compute it to leading order in $d$. We measure lengths in units of $d$ rows and time
in units of $d$ rounds, so that a moving corner or edge advances at unit
speed, by $d$ rows in $d$ rounds, and the one-step offsets are negligible, and write $\nu_2=n_2/n$ and
$\nu_4=n_4/n$, with $0\leq \nu_2,\nu_4\leq1$ and $\nu_2+\nu_4\geq1$ by \Cref{eq:members}, for the
fractions of their displacements that corners~$2$ and~$4$ complete before the
boundary exchange, and measure the time $t$ from the
start of the rotation. Before the exchange, corner~$2$ travels a distance $\nu_2$
and corner~$4$ a distance $\nu_4$, each starting as late as possible
(\Cref{sec:family}). This growth phase therefore lasts
$T_{\mathrm{g}}=\max(\nu_2,\nu_4)$, with corner~$2$ starting at $t=T_{\mathrm{g}}-\nu_2$ and corner~$4$ at
$t=T_{\mathrm{g}}-\nu_4$. The lower edge moves out with corner~$2$ and the upper edge with
corner~$4$, so that the patch has grown by $[t-T_{\mathrm{g}}+\nu_2]_+$ below and
$[t-T_{\mathrm{g}}+\nu_4]_+$ above, with $[x]_+=\max(x,0)$, and its height is that of the
original patch, $1$ in these units, plus the two growths:
\[
  h_{\mathrm{g}}(t) = 1+[t-T_{\mathrm{g}}+\nu_2]_+ + [t-T_{\mathrm{g}}+\nu_4]_+,\qquad 0\leq t\leq T_{\mathrm{g}}.
\]
After the exchange, both corners start moving at once and travel their
remaining distances, $1-\nu_2$ for corner~$2$ and $1-\nu_4$ for corner~$4$, so that
this contraction phase lasts $T_{\mathrm{c}}=1-\min(\nu_2,\nu_4)$ and the rotation ends at
$t=T_{\mathrm{g}}+T_{\mathrm{c}}$. At the exchange, each edge moves in at once to $d$ rows from the corner that it faces, which removes an excess of $\nu_2+\nu_4-1$ at each edge in no time at this order, so that the patch then extends $1-\nu_2$ above and $1-\nu_4$ below the original support. The upper edge then moves in with corner~$2$ and the lower edge with
corner~$4$, so that the patch has contracted by $\min(t-T_{\mathrm{g}},1-\nu_2)$ above and
$\min(t-T_{\mathrm{g}},1-\nu_4)$ below, and its height is the original height plus the remaining excursions:
\[
    h_{\mathrm{c}}(t) = 1+\bigl[1-\nu_2-\min(t-T_{\mathrm{g}},1-\nu_2)\bigr]+\bigl[1-\nu_4-\min(t-T_{\mathrm{g}},1-\nu_4)\bigr],\qquad T_{\mathrm{g}}\leq t\leq T_{\mathrm{g}}+T_{\mathrm{c}}.
\]
The rotation thus takes
\begin{equation}
  (T_{\mathrm{g}}+T_{\mathrm{c}})\,d=(1+|\nu_2-\nu_4|)\,d
  \label{eq:family-rounds}
\end{equation}
rounds, the leading order of the $d+3+2|n_2-n_4|$ rounds of
\Cref{sec:family}. Its largest patch has $(1+\nu_2+\nu_4)\,d$ rows, and its volume, the width
$d$ times the integral of the height over time, is
\begin{equation}
\begin{aligned}
  \frac{V}{d^3} &= \int_0^{T_{\mathrm{g}}} h_{\mathrm{g}}(t)\,\mathrm{d}t
                 + \int_{T_{\mathrm{g}}}^{T_{\mathrm{g}}+T_{\mathrm{c}}} h_{\mathrm{c}}(t)\,\mathrm{d}t \\
  &= \Bigl[T_{\mathrm{g}}+\frac{\nu_2^2}{2}+\frac{\nu_4^2}{2}\Bigr] +
   \Bigl[T_{\mathrm{c}}+\frac{(1-\nu_2)^2}{2}+\frac{(1-\nu_4)^2}{2}\Bigr] \\
  &= 1+|\nu_2-\nu_4|+\frac{\nu_2^2+\nu_4^2+(1-\nu_2)^2+(1-\nu_4)^2}{2},
\end{aligned}
\label{eq:family-volume}
\end{equation}
the two brackets being the volumes of the growth and of the contraction,
which \Cref{fig:family-volume-areas} decomposes into triangles. In the growth, the original height contributes $T_{\mathrm{g}}$
and each edge a triangle, $\nu_2^2/2$ or $\nu_4^2/2$, as it moves out. In the
contraction, the original height contributes $T_{\mathrm{c}}$ and each edge a triangle, $(1-\nu_2)^2/2$ or $(1-\nu_4)^2/2$, as it moves in with the corner that it faces, so that the volume is unchanged by the time reversal $(\nu_2,\nu_4)\to(1-\nu_2,1-\nu_4)$ of \Cref{sec:family}. \Cref{fig:family-tradeoffs} shows these quantities for every
member.

\Cref{eq:family-volume} is smallest at $\nu_2=\nu_4=1/2$, where $V=3d^3/2$: among
the members of the family, the balanced rotation has the smallest leading
volume.

\subsection{Lower bound on the leading-order volume}
\label{sec:volume-bound}

The minimum of \Cref{eq:family-volume} is taken only over the family, in which the steps of the
corners are timed in a particular way: before the exchange as late as
possible, and after it starting together (\Cref{sec:family}). Other
timings satisfy the same conditions, for instance with one corner pausing
while the other moves, or with the two corners taking their steps in turn,
and the question is whether any of them has a smaller volume. None has. To leading order in $d$, $3d^3/2$ is a lower bound on the volume of every
rotation built from such patches and steps of two rows, however these steps are
timed. The argument uses only two consequences of the condition of \Cref{sec:distance}:
the distance of every patch and the limit of two rows every two rounds on the steps of each corner. Faster
corners could reduce the volume below this bound, but they reduce the
distance (\Cref{sec:distance}).

The idea is to measure the progress of the rotation by the distance that the
corners have travelled rather than by the number of rounds. The first condition fixes the smallest height of the patch at each point of this
progress, and the second the shortest time in which it can be made. Let $s$
be the sum of the distances, in rows, travelled so far
by corners~$2$ and~$4$; each of them travels $d$ rows at this order, so that
$s$ grows from $0$ to $2d$. Before the boundary
exchange, the patch must extend $d$ rows below corner~$2$ and $d$ rows above
corner~$4$, so that it has at least $d+s$ rows; after the exchange, it must
extend $d$ rows above corner~$2$ and below corner~$4$, so that it has at
least $3d-s$. Since each corner advances by at most two rows every two rounds, $s$
grows by at most two rows per round up to a constant, and each row of $s$ takes at least half
a round to leading order. The volume, the width $d$ times the integral of the height over
time, is therefore at least
\[
  \frac{d}{2}\left(\int_0^{s_f}(d+s)\,\mathrm{d}s+\int_{s_f}^{2d}(3d-s)\,\mathrm{d}s\right)
  = \frac{d}{2}\left(4d^2-2ds_f+s_f^2\right),
\]
where $s_f$ is the value of $s$ at the boundary exchange. The bound is
smallest, $3d^3/2$, for $s_f=d$, when the two corners are level at the
exchange, and it is attained when, in addition, both corners move at full
speed throughout, which is what the balanced rotation does. Likewise, no
such rotation takes fewer than $d$ rounds, the time that each
corner needs to travel its $d$ rows.

\section{A fully spaced schedule}
\label{app:spaced}

\begin{figure*}[t]
  \centering
  \includegraphics{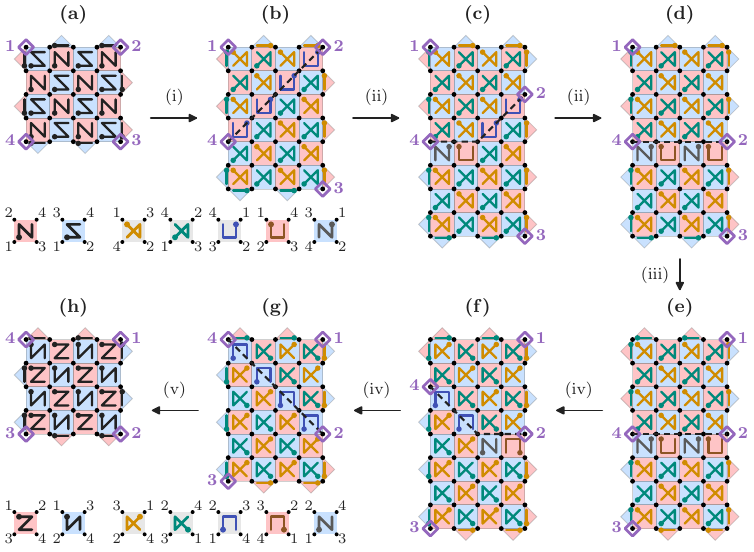}
  \caption{Gate orders of the fully spaced schedule in each patch of the sequential rotation at $d=5$, with the panels and the drawing of the orders as in \Cref{fig:schedule-orders}. The $X$-type checks act in a block of four layers, during which the auxiliary qubits of the $Z$-type checks are measured and reset, and the $Z$-type checks in the next block of four, during which those of the $X$-type checks are measured and reset; below each row of panels, each order that they use is drawn with the layer of each gate within its block, at the corresponding corner, on a plaquette in the colour of the type of the checks that use it (grey for both types). In (b)--(g), the dashed line is the dividing path, across which the two types exchange the diagonal orders (orange and teal). The checks on its diagonal piece (indigo) and the $X$- and $Z$-type checks of the row just below a horizontal piece (brown and grey) use orders whose last two gates share a column. The orders of (f) and (g) are those of (b)--(e) rotated by $180^\circ$, with the diagonal orders also exchanged between the types. The four-layer patches (a) and (h) use N- and Z-shaped orders (black).}
  \label{fig:spaced-schedule}
\end{figure*}

The schedule of \Cref{sec:schedule}, shown there for the sequential rotation and valid for every member of the family, keeps the distance with six layers of two-qubit gates, two more than a four-layer schedule, which lengthens every round. Here, we give a four-layer fully spaced schedule, where the two-qubit gates of one check type are performed in four layers before the two-qubit gates of the other check type are performed in another four layers. We again show it for the sequential rotation (\Cref{fig:spaced-schedule}), and it applies in the same way to every member.

In a simultaneous four-layer schedule, the gates of both types act in the same four layers, and conditions~(a) and~(b) together then admit only N- and Z-shaped orders (\Cref{sec:hooks}). If instead all the gates of the $X$-type checks act in four layers and all those of the $Z$-type checks in four further layers, the two types are fully spaced in time. In a fully spaced schedule, on every data qubit that an $X$-type and a $Z$-type check share, the gate of the $X$-type check comes first, so that condition~(b) holds automatically and condition~(a) constrains only checks of the same type. The diagonal orders of \Cref{sec:schedule} then fit in the four layers of their type. While the gates of one type act, the auxiliary qubits of the other type can be measured and reset, so that a round takes as long as a four-layer round -- four layers and one measurement and reset, as long as the measurement and reset take at least as long as four layers. This leads to negligible time overhead relative to a simultaneous four-layer schedule.

The orders follow the rule of \Cref{sec:schedule}, with the same dividing path (\Cref{fig:spaced-schedule}). In the patches in which corner~$2$ lies above corner~$4$ or level with it, (b)--(e), the $X$-type checks below the path use the base orange order, (NW, SE, NE, SW), and the $Z$-type checks its reverse, (SW, NE, SE, NW); above the path, the two types exchange them, which reverses the short hooks there. As in \Cref{sec:schedule}, the checks on the diagonal piece of the path and those of the row just below a horizontal piece take orders whose long hooks run along columns: the U-shaped order (NE, SE, SW, NW) on the diagonal piece, and, in the row below a horizontal piece, the U-shaped order (NW, SW, SE, NE) for the $X$-type checks and the N-shaped order (NE, SE, NW, SW) for the $Z$-type checks. In (f) and (g), where the path falls, every order is rotated by $180^\circ$, and the two types also exchange the diagonal orders. The four-layer initial and final patches keep their orders, with the $X$-type checks first.

With the dividing path of each patch, this schedule satisfies condition~(a) in every patch of every member, and the circuit-level fault distance is $d$ in both memory bases under the SI1000 noise model in every case that we checked.

\section{Simulation methods}
\label{app:methods}

\subsection{Experiment and circuits}
\label{app:methods-circuits}

Since the preparation and readout of the experiment of
\Cref{fig:ler-experiments} are ideal, every check has an ideal value at both
ends of the noisy block. Detectors compare the first noisy outcome of each
check with its ideal value at the start and its last noisy outcome with its
ideal value at the end, so that errors in the first and last rounds are also
detected and the experiment probes the logical Hadamard alone. We compile
the circuits into CNOT, CZ, and Hadamard gates, with resets and measurements
in the $X$ and $Z$ bases, and simulate them under the SI1000 noise
model~\cite{gidney2022benchmarking} with physical error rate $p$; in the
previous construction, the SWAP layers are merged into the
syndrome-extraction rounds as in Ref.~\cite{geher2024error}, which keep their
four layers of two-qubit gates. We compute every circuit-level fault distance
quoted in the text as the weight of the shortest undetectable logical error
in the detector error model of the circuit, decomposed into graphlike errors,
with Stim's \texttt{shortest\_graphlike\_error}~\cite{gidney2021stim}.

\subsection{Estimates of the logical error probabilities and their ratios}
\label{app:statistics}

Each point of \Cref{fig:ler}(a) is obtained from $N$ shots of the experiment
of \Cref{fig:ler-experiments}, $k$ of which end with a logical error, with
$k\geq4000$ for every point. We estimate the logical error probability by
$\hat\varepsilon=k/N$, with the binomial standard deviation
\begin{equation}
  \sigma=\sqrt{\hat\varepsilon(1-\hat\varepsilon)/N},
\end{equation}
which gives the error bars of \Cref{fig:ler}(a). Since
$\sigma/\hat\varepsilon\approx1/\sqrt{k}$ for $\hat\varepsilon\ll1$, the relative standard deviation of every logical error probability is at most $1/\sqrt{4000}\approx1.6\%$, and that of every ratio of two of them at most $\sqrt{2}\times1.6\%\approx2.2\%$.

For a gradual logical Hadamard and the time-like one at the same distance,
\Cref{fig:ler}(b) shows the ratio
$r=\hat\varepsilon^{\mathrm{prev}}/\hat\varepsilon$ at
$p=1.3\times10^{-3}$. Since the two estimates come from independent
simulations, its standard deviation is, to first order in the relative
standard deviations,
\begin{equation}
  \sigma_r=r\,\sqrt{\bigl(\sigma^{\mathrm{prev}}/\hat\varepsilon^{\mathrm{prev}}\bigr)^2
  +\bigl(\sigma/\hat\varepsilon\bigr)^2},
\end{equation}
which gives the error bars of \Cref{fig:ler}(b), and the reductions of the
logical error probability quoted in \Cref{sec:numerics} are $1-1/r$. Since
the ratio is nearly independent of $p$ below $p\approx3\times10^{-3}$
(\Cref{sec:numerics}), choosing any other simulated $p$ in this range changes
each reduction by at most $5$ percentage points.

\subsection{Leading-order coefficient}
\label{app:methods-coefficient}

Well below threshold, the logical error probability is dominated by the sets of $(d+1)/2$ faults that the decoder fails to correct, so that $\varepsilon\approx W p^{(d+1)/2}$, with
\begin{equation}
  W=\sum_{S\in\mathcal{F}}\ \prod_{e\in S}\frac{q_e}{p},
\end{equation}
where $\mathcal{F}$ is the set of distinct failing sets and $q_e$ is the probability of fault $e$, an edge of the detector graph. Together with the decoder's correction, each failing set forms an undetected logical error of weight $d$ or $d+1$. We enumerate these logical errors as paths between boundaries in the detector graph, collect the distinct sets of $(d+1)/2$ of their faults, and decode each with PyMatching, as in the simulations, which is feasible up to $d=7$.

\section{Yoked surface codes}
\label{app:yoked}

A yoked surface code~\cite{gidney2023yoked} concatenates surface-code
patches, the inner code, with a quantum parity-check code, the outer code,
whose stabilizers are products of logical operators of several patches.
They are measured periodically by lattice surgery, and their outcomes
allow the decoder to correct logical errors of single patches. In a
one-dimensional (1D) yoked surface code, the $m$ patches of a row form, for even $m$, the
$[[m,m-2,2]]$ code, whose stabilizers are $\bar X^{\otimes m}$ and
$\bar Z^{\otimes m}$; two-dimensional yoked codes add such checks along
the columns of an array. Ref.~\cite{gidney2023yoked} estimates that 1D
yoking nearly doubles the number of logical qubits per physical qubit in
hot storage.

In the construction of Ref.~\cite{gidney2023yoked}, the $m$ patches, of
distance $d$, lie in a row, one column of data qubits apart, and a
workspace patch of $d$ rows that spans the row lies one row of data qubits
below them. To measure $\bar X^{\otimes m}$, the workspace is measured
together with the data patches for $2d$ rounds, then split into $m$
pieces by measuring in the $X$ basis the column of its data qubits below
each gap between neighbouring data patches. Each piece is the block of
$d\times d$ data qubits of the workspace directly below one data patch, in
the same columns, and is merged with that patch through the
intermediate row of data qubits, a leg, for $d$ rounds. The $2d$ rounds
before the split protect the outer code against a short error chain in
the routing region that joins two adjacent legs, which is equivalent to
logical errors on two data patches and is detected by neither outer-code
stabilizer; Ref.~\cite{gidney2023yoked} obtains this protection to
distance $2d$ by extending the routing region in time rather than in
space. To measure $\bar Z^{\otimes m}$ next, each patch must present
$\bar Z$ on a boundary facing a workspace, so the patches are rotated by
steps~(i)--(iii) with $h=2d+1$ here, which displaces each of them by $d+1$
rows onto the region of the workspace. The workspace of the second
measurement is placed in the region that the patches have vacated, so
that the whole measurement fits within $2d+1$ rows, and the measurement of
$\bar Z^{\otimes m}$ is the time reversal of that of
$\bar X^{\otimes m}$. The two measurements take $3d+2d+3d=8d$ rounds, of
which the rotation accounts for $2d$ (\Cref{fig:yoked-volume}). Their
volume, counted as in \Cref{sec:volume} from the stages of our
implementation for $m=1$ to $4$ and every odd $d$ from $3$ to $11$, is
\[
  V_{\mathrm{yoke}} = 16d^3m + 8d^2m - 4d^2 - 2dm,
\]
whose leading term is that of $2m$ patches of $d^2$ data qubits held for
$8d$ rounds; the rotations account for a quarter of it.

\begin{figure*}[t]
  \centering
  \includegraphics{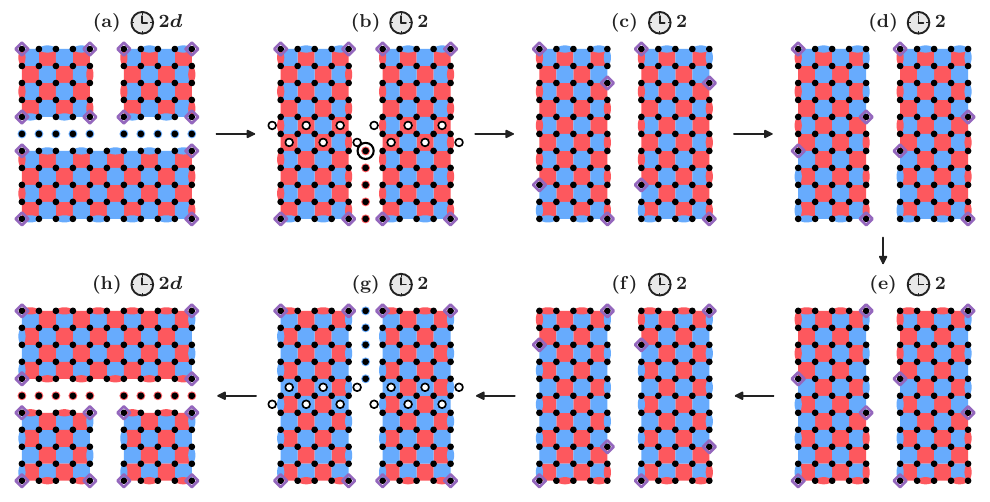}
  \caption{Patches of the measurement of $\bar X^{\otimes m}$ and
  $\bar Z^{\otimes m}$ with the merged gradual rotation, for $m=2$ data
  patches of distance $d=5$, with colours, markers, weight-one stabilizers,
  and clocks as in \Cref{fig:gradual-rotation}. (a)~The data patches (top)
  and the workspace (bottom), measured separately; the routing rows between
  them are prepared in the $Z$ basis at the end. (b)~The first merged patch:
  the column of workspace qubits below the gap between the data patches is
  measured in the $X$ basis, and the first outcomes of the $X$-type checks
  along the routing rows (white dots), with the outcome of the ringed qubit,
  give $\bar X^{\otimes m}$. (c)--(f)~The merged patches in which the two side
  corners of each merged patch move by two rows every two rounds; the upper
  and lower boundaries exchange their types between (d) and~(e). (g)~The last
  merged patch: the last outcomes of the $Z$-type checks along the routing
  rows (white dots) give $\bar Z^{\otimes m}$, and the column between the
  pieces of the new workspace is prepared in the $Z$ basis at the end.
  (h)~The rotated data patches (bottom) and the new workspace (top),
  measured separately after the routing rows are measured in the $X$
  basis.}
  \label{fig:yoked-stages}
\end{figure*}

A gradual rotation absorbs the two lattice surgeries. Since the workspace
already occupies the region next to each data patch, the rotation does not grow the patch but takes place on a merged patch of fixed size, in which the
two side corners move at the same time and symmetrically about its centre, as
in the balanced rotation, two rows every two rounds. Each data patch, the routing row below it, and its
piece of the workspace then form a merged patch of $2d+1$ rows, and the
measurement consists of three parts (\Cref{fig:yoked-stages}).
\begin{enumerate}
  \item \emph{Memory before $\bar X^{\otimes m}$.} The data patches and
  the workspace are measured as separate patches for $2d$ rounds, as in
  Ref.~\cite{gidney2023yoked}, after which the routing rows are prepared
  in the $Z$ basis.
  \item \emph{Merged rotation.} A sequence of $d+1$ merged patches is
  measured, each for two rounds. In the first, the workspace qubits
  between the pieces are measured in the $X$ basis, and the routing rows
  join each data patch to its piece; the first outcomes of the new
  $X$-type checks along the routing rows, together with the outcomes of
  those measured qubits that lie in the upper row of the workspace, give
  $\bar X^{\otimes m}$. From one merged patch to the
  next, the logical corner on the right edge descends by two rows from the
  upper end of that edge and the one on the left edge rises by two rows
  from its lower end, and once the two have passed each other the upper and
  lower boundaries change type, as in step~(iii) of the sequential rotation
  (\Cref{sec:gradual-rotation}). In the last merged patch, both corners have
  traversed their edges, the rotated data patch occupies the lower $d$
  rows and its piece of the workspace the upper $d$, and the qubits between
  the pieces are prepared in the $Z$ basis.
  \item \emph{Memory after $\bar Z^{\otimes m}$.} The routing rows are
  measured in the $X$ basis, which splits each merged patch into the
  rotated data patch and its piece, the pieces now forming a single
  workspace, and the patches are measured for $2d$ rounds. The last
  outcomes of the $Z$-type checks along the routing rows in the last merged
  patch give $\bar Z^{\otimes m}$.
\end{enumerate}
The measurement of both stabilizers then takes $2d+2(d+1)+2d=6d+2$ rounds
rather than $8d$, within the same $2d+1$ rows, and its volume, counted in
the same way for the same $m$ and $d$, is
\[
  V'_{\mathrm{yoke}} = 12d^3m + 10d^2m + 2dm - 4d^2,
\]
which tends to three quarters of $V_{\mathrm{yoke}}$ at large $d$ and is
$80\%$ of it for $m=4$ and $d=5$.

\bibliography{references}

\end{document}